\documentclass[12pt,technote, onecolumn, draft]{IEEEtran}

\usepackage{amsmath,amsfonts}
\usepackage{algorithmic}
\usepackage{array}
\usepackage[caption=false,font=normalsize,labelfont=sf,textfont=sf]{subfig}
\usepackage{textcomp}
\usepackage{textcomp}
\usepackage{xcolor}
\usepackage{tikz}
\usepackage{caption}
\usepackage[justification=centering]{caption}
\usepackage{stfloats}
\usepackage{url}
\usepackage{verbatim}
\usepackage{graphicx}
\usepackage{amsmath}    
\usepackage{amsthm} 
\usepackage{mathrsfs}
\usepackage{amssymb}
\usepackage{cleveref}
\usepackage{cite}
\usepackage{algorithm}        
\usepackage{algorithmic}

\newtheorem{theorem}{Theorem}[section]
\newtheorem{corollary}[theorem]{Corollary}
\newtheorem{definition}{Definition}

\newtheorem{lemma}{Lemma}
\newtheorem{remark}{Remark}
\newtheorem{example}{Example}
\newtheorem{construction}{Construction}
\ifCLASSINFOpdf
\else
\fi

\begin{document}

\title{Coding Bounds for Robust Network Function Computation}

\author{Qin Zhou, Fang-Wei Fu
\IEEEcompsocitemizethanks{\IEEEcompsocthanksitem Qin Zhou and Fang-Wei Fu are with the Chern Institute of Mathematics and LPMC, Nankai University, Tianjin 300071, China, Emails: qinzhou@mail.nankai.edu.cn, fwfu@nankai.edu.cn.}
\IEEEcompsocitemizethanks{\IEEEcompsocthanksitem This paper was presented in part at the 2024 IEEE Information Theory Workshop (ITW)\cite{ZF2024}.}
\thanks{This research is supported by the National Key Research and Development Program of China (Grant No. 2022YFA1005000), the National Natural Science Foundation of China (Grant Nos. 62371259), the Fundamental Research Funds for the Central Universities of China (Nankai University), and the Nankai Zhide Foundation.
}
}
\maketitle

\begin{abstract}
In this paper, we investigate the robust network function computation problem in directed acyclic networks, where a sink node is required to compute a target function with zero error while communication links may suffer from errors. Given that up to \(\tau\) communication links may be corrupted, the robust computing capacity is defined as the maximum average number of times the target function can be computed with zero error per network use. For arbitrary target functions, we establish a necessary condition for the robust computing capacity to be strictly positive, yielding improved cut-set upper bounds. Focusing on vector-linear target functions, we exploit the algebraic structure of the coefficient matrix \(T\) to derive two upper bounds on the robust computing capacity, and prove that they are tight when \(T\) is invertible and \(2\tau\) is less than the minimum cut capacity of the network. For linear or identity functions, we fully characterize the robust computing capacity for networks where a global cut serves as the minimum cut. Furthermore, we investigate function-computing linear error-correcting codes for arbitrary target functions over $\mathbb{F}_{q}$. We define a minimum distance to measure the error-tolerant capability and propose both a Singleton-like bound and a Hamming-like bound. For vector-linear functions, our Singleton-like bound strictly improves upon the existing bound, and we demonstrate its tightness in certain scenarios. 
\end{abstract}


\section{Introduction}
Network function computation has attracted considerable attention for applications including cloud computing, distributed systems, the Internet of Things, and distributed data processing \cite{DPK2016}. However, network communications may suffer from link failures \cite{KM2003}, random noise \cite{CY2002}, and adversarial attacks \cite{JLKH2008}, which motivates the design of network codes capable of tolerating link errors.

In a directed acyclic network, a sink node is required to compute a target function of messages generated at multiple source nodes. This problem is known as network function computation. When up to \(\tau\) communication links are subject to errors, this problem is referred to as the robust network function computation problem. The robust computing rate is defined as the average number of times the target function can be computed with zero error per network use, and the robust computing capacity is the maximum achievable computing rate. In \cite{WXG2023}, Wei et al. investigated this model of robust network function computation, derived cut-set upper bounds on the robust computing capacity, and defined a minimum distance of linear network codes for computing linear functions, along with a Singleton-like bound. Furthermore, in their follow-up work \cite{wei2024linear}, they analyzed the tightness of these cut-set upper bounds. Provided that the number of link errors \(\tau\) is less than half of the minimum cut capacity, they proved that linear network codes can achieve the bounds for computing the sum function, and attain the integral part of the bounds for computing the identity function. However, characterizing the exact robust computing capacity for general networks and arbitrary target functions remains an open problem.

In the absence of link errors, the robust problem degenerates to standard network function computation \cite{AFKZ2013, AF2014, AFKZ2011, HTYG2018, GYYL2019,rai2012network}. Appuswamy et al. \cite{AFKZ2011, AFKZ2013, AF2014} derived cut-set upper bounds on the computing capacity under topological or functional constraints. Huang et al. \cite{HTYG2018} derived a universal cut-set bound for arbitrary networks and target functions, and established its tightness for general functions on multi-edge trees and for identity or sum functions on arbitrary networks. Guang et al. \cite{GYYL2019} further improved this bound via strong partitions of cuts. Beyond robustness against errors, security is another critical dimension in network function computation. In secure network function computation, the objective is to compute the target function while protecting source messages from eavesdropping \cite{GBY2024, BGY2026, ZF2026,xu2026network, WBG2026}.

When the target function is the identity function, the robust network function computation problem reduces to the network error correction problem, where the sink node is required to recover the raw source messages despite the presence of link errors. In the error-free regime, this further reduces to classical network coding \cite{ACLY2000, LYC2003, Y2008, YLC2005, FS2007, FS20072}. Ahlswede et al. \cite{ACLY2000} proved that the network capacity satisfies the max-flow min-cut theorem, and Li et al. \cite{LYC2003} showed that linear network coding achieves this capacity. For error-prone links, Cai and Yeung \cite{CY2002, CY2006, YC2006} introduced network error correction and generalized the Hamming bound, the Singleton bound, and the Gilbert–Varshamov bound to network error-correcting codes. Yang et al. \cite{YYN2011} further refined these coding bounds. Additionally, various construction schemes for linear network codes attaining the Singleton bound have been developed in \cite{guang2013construction, guang2023revisit, matsumoto2011construction, YYN2011, zhang2008linear}.

In this paper, we consider the robust network function computation problem introduced in \cite{WXG2023}. This model reduces to the error-free network function computation model when \(\tau=0\). Our main contributions are summarized as follows:

\begin{enumerate}
    \item For arbitrary target functions, we establish a necessary condition for the robust computing capacity to be strictly positive, which yields improved upper bounds on the robust computing capacity. Focusing on vector-linear target functions, we derive two cut-set upper bounds on the robust computing capacity by exploiting the algebraic structure of the coefficient matrix \(T\). We analyze the tightness of these bounds and prove that they are tight when \(T\) is invertible and \(2\tau < C_{\min}\), where \(C_{\min}\) is the minimum cut capacity of the network. Furthermore, we fully characterize the robust computing capacity for computing linear or identity functions in networks where a global cut serves as the minimum cut. Since the difference between the two bounds lies in whether a strong partition is applied to the cut set, we demonstrate that strong partitions strictly improve the bounds for a specific case of computing vector-linear functions, extending this advantage beyond nonlinear scenarios such as the arithmetic sum function \cite{GYYL2019}.
    
    \item We investigate linear error-correcting network codes for computing arbitrary target functions over \(\mathbb{F}_q\). Generalizing the distance metric in \cite{WXG2023}, we define the minimum distance of a linear network code and propose both a Singleton-like bound and a Hamming-like bound. When the target function is vector-linear, we show that our Singleton-like bound strictly improves upon the one in \cite{WXG2023}. We also demonstrate the tightness of this bound in certain scenarios. Furthermore, we show that, in specific settings, our Hamming-like bound outperforms the result in \cite{WXG2023}, though it is less tight than our Singleton-like bound.
\end{enumerate}

The remainder of this paper is organized as follows. In Section II, we present the notations and definitions used throughout the paper. In Section III, we first review the upper bounds on the computing capacity for arbitrary target functions, then propose improved upper bounds on the robust computing capacity, and analyze their tightness. In Section IV, we define the minimum distance for linear network codes and propose the Singleton-like bound and the Hamming-like bound. Finally, in Section V, we conclude the paper and discuss directions for future research.

\section{Preliminaries}

Let \(\mathcal{G}=(\mathcal{V},\mathcal{E})\) be a directed acyclic graph, where \(\mathcal{V}\) and \(\mathcal{E}\) are a finite vertex set and a finite edge set, respectively. We allow multiple edges between two nodes. Thus, it is reasonable to assume that the capacity of each edge is one with respect to a finite alphabet \(\mathcal{B}\), i.e., a symbol taken from the alphabet \(\mathcal{B}\) can be reliably transmitted on each edge for one use of the network. For an edge \(e \in \mathcal{E}\), we use \(\operatorname{tail}(e)\) and \(\operatorname{head}(e)\) to denote the tail node and the head node of \(e\). For a node \(v \in \mathcal{V}\), let
\[
\operatorname{In}(v) = \{e \in \mathcal{E} : \operatorname{head}(e) = v\} \quad \text{and} \quad \operatorname{Out}(v) = \{e \in \mathcal{E} : \operatorname{tail}(e) = v\}.
\]

In the graph \(\mathcal{G}\), an edge sequence \((e_{1},e_{2},\cdots,e_{m})\) is called a path from node \(u\) to node \(v\), if \(\operatorname{tail}(e_{1})=u\), \(\operatorname{head}(e_{m})=v\) and \(\operatorname{tail}(e_{i+1})=\operatorname{head}(e_{i})\) for \(i=1,2,\cdots,m-1\). Such a path may also be called a path from edge \(e_1\) to edge \(e_m\), from edge \(e_1\) to node \(v\), or from node \(u\) to edge \(e_m\). Let \(S \subseteq \mathcal{V}\) be the set of source nodes \(\sigma_{1},\sigma_{2},\cdots,\sigma_{s}\), and let \(\rho \in \mathcal{V} \setminus S\) be the single sink node. The graph \(\mathcal{G}\), together with \(S\) and \(\rho\), forms a network \(\mathcal{N}\), which is denoted by \(\mathcal{N}=(\mathcal{G},S,\rho)\). Without loss of generality, we assume that each source node \(\sigma_{i}\) has no input edges, i.e., \(\operatorname{In}(\sigma_i)=\varnothing\) for \(1\le i\le s\), and that there exists a directed path from every node \(v \in \mathcal{V}\setminus \{\rho\}\) to \(\rho\) in \(\mathcal{G}\). Then, due to the acyclicity of \(\mathcal{G}\), the sink node \(\rho\) has no outgoing edges, i.e., \(\operatorname{Out}(\rho)=\varnothing\).

For two nodes \(u, v \in \mathcal{V}\), an edge set \(C \subseteq \mathcal{E}\) is called a cut separating \(u\) from \(v\) if every directed path from \(u\) to \(v\) contains at least one edge in \(C\). The capacity of a cut \(C\), denoted by \(|C|\), is the number of edges in it. A minimum cut between \(u\) and \(v\), denoted by \(\operatorname{mincut}(u, v)\), is a cut separating \(u\) from \(v\) with minimum capacity. Similarly, for an edge set \(E \subseteq \mathcal{E}\) and a node \(v \in \mathcal{V}\), an edge set \(C \subseteq \mathcal{E}\) is a cut separating \(E\) from \(v\) if every directed path from any edge \(e\in E\) to \(v\) contains at least one edge in \(C\). The corresponding minimum cut is denoted by \(\operatorname{mincut}(E,v)\).

\subsection{Model of Network Function Computation}

In the network function computing problem, the sink node \(\rho\) is required to compute a target function \(f\) with zero error. The target function \(f\) is of the form
\[ f :  \mathcal{A}^{s} \rightarrow \mathcal{O}, \]
where \(\mathcal{A}\) and \(\mathcal{O}\) are finite alphabets, and the \(i\)-th argument of \(f\) is generated at the \(i\)-th source node \(\sigma_{i}\) for each \(i \in \{1,2,\cdots,s\}\). We denote the above model of network function computation by \((\mathcal{N},f)\). Let \(k\) and \(n\) be two positive integers. A \((k, n)\) function-computing network code \(\mathcal{C}\) over \(\mathcal{B}\) enables the sink node \(\rho\) to compute the target function \(f\) \(k\) times by transmitting at most \(n\) symbols in \(\mathcal{B}\) on each edge in \(\mathcal{E}\), which is defined as follows. First, let a vector \(\mathbf{x}_{i}=(x_{i,1},x_{i,2},\cdots,x_{i,k})\) of length \(k\) denote the source message generated by the \(i\)-th source node \(\sigma_{i}\). Furthermore, let \(\mathbf{x}_{S}=(\mathbf{x}_{1},\mathbf{x}_{2},\cdots,\mathbf{x}_{s})\) denote the source message vector generated by all source nodes. Computing the target function \(k\) times means that the \(k\) values
\[ f(\mathbf{x}_{S})=(f(x_{1,j},x_{2,j},\cdots,x_{s,j}): j=1,2,\cdots,k) \]
are required to be computed at the sink node \(\rho\) with zero error.

A \((k, n)\) function-computing network code \(\mathcal{C}\) consists of a set of local encoding functions \(\{\theta_{e} : e \in \mathcal{E}\}\), where
\[
\theta_e :
\begin{cases}
\mathcal{A}^{k} \to \mathcal{B}^{n}, & \text{if } \operatorname{tail}(e)=\sigma_i \text{ for some } i, \\
\displaystyle \prod_{d \in \operatorname{In}(\operatorname{tail}(e))} \mathcal{B}^{n} \to \mathcal{B}^{n}, & \text{otherwise}.
\end{cases}
\]
With this encoding mechanism, the messages transmitted on all edges are determined recursively. Let \(u_{e} \in \mathcal{B}^{n}\) denote the message transmitted on edge \(e\). Then \(u_{e}\) is a function of all source messages, i.e.,
\[
u_{e} = g_{e}(\mathbf{x}_{S})=g_{e}(\mathbf{x}_{1},\mathbf{x}_{2},\cdots,\mathbf{x}_{s}),
\]
where \(g_{e}\) is called the global encoding function for \(e\). For any edge set \(E \subseteq \mathcal{E}\), let \(g_{E}(\mathbf{x}_{S})=(g_{e}(\mathbf{x}_{S}) : e \in E)\). Specifically, if \(e\) is an outgoing edge of some source node \(\sigma_i\), then \(u_e = \theta_e(\mathbf{x}_i)\); otherwise,
\[
u_e = \theta_e\!\left( g_{\operatorname{In}(\operatorname{tail}(e))}(\mathbf{x}_S) \right).
\]

Furthermore, the network code \(\mathcal{C}\) includes a decoding function
\[ \phi : \prod_{d \in \operatorname{In}(\rho)} \mathcal{B}^{n} \rightarrow \mathcal{O}^{k} \]
at the sink node \(\rho\). If \(\phi(g_{\operatorname{In}(\rho)}(\mathbf{x}_{S})) = f(\mathbf{x}_{S})\) for all source messages \(\mathbf{x}_{S} \in  \mathcal{A}^{sk}\), then the network code \(\mathcal{C}\) is said to be feasible for the model \((\mathcal{N},f)\), and \(\frac{k}{n}\log_{|\mathcal{B}|}|\mathcal{A}|\) is called an achievable computing rate. A nonnegative real number \(r\) is called achievable for the model \((\mathcal{N}, f)\) if for every \(\epsilon > 0\), there exists a \((k, n)\) network code that is feasible such that
\[ \frac{k}{n}\log_{|\mathcal{B}|}|\mathcal{A}| > r-\epsilon. \] 
The computing rate region for the model \((\mathcal{N},f)\) is defined as
\[ \mathcal{R}(\mathcal{N},f) = \{r:r \ \text{is achievable for}\ (\mathcal{N},f) \}, \]
which is closed and bounded. The computing capacity of the network \(\mathcal{N}\) with respect to the target function \(f\) is defined as
\[ C(\mathcal{N}, f) \triangleq \max\{r:r\in \mathcal{R}(\mathcal{N},f)\}. \]

\subsection{Model of Robust Network Function Computation}

For any edge \(e \in \mathcal{E}\), let \(z_e \in \mathcal{B}^n\) denote the error on \(e\). If no error occurs on \(e\), then \(z_e = \mathbf{0}\); otherwise, \(z_e \neq \mathbf{0}\). We call the vector \(\mathbf{z} = (z_e : e \in \mathcal{E}) \in (\mathcal{B}^n)^{|\mathcal{E}|}\) an error vector. Let \(u_e \in \mathcal{B}^n\) be the message transmitted on \(e\) when no error occurs, and let \(\tilde{u}_e \in \mathcal{B}^n\) be the message actually transmitted on \(e\). Then
\[ \tilde{u}_e = u_e + z_e. \]

Given a \((k,n)\) network code \(\mathcal{C}=\{\theta_{e}:e\in \mathcal{E}; \phi\}\) in the network \(\mathcal{N}\), if the source message vector and the error vector are \(\mathbf{x}_{S}\) and \(\mathbf{z}\) respectively, then the message \(\tilde{u}_{e}\) can be recursively determined by the local encoding functions \(\theta_{e}\). That is, \(\tilde{u}_{e}\) is a function of \(\mathbf{x}_{S}\) and \(\mathbf{z}\):
\[ \tilde{u}_{e} = \tilde{g}_{e}(\mathbf{x}_{S},\mathbf{z}), \]
where \(\tilde{g}_{e}\) is called the extended global encoding function for \(e\). Similarly, for any edge set \(E \subseteq \mathcal{E}\), \(\tilde{g}_E(\mathbf{x}_S, \mathbf{z}) = ( \tilde{g}_e(\mathbf{x}_S, \mathbf{z}) : e \in E )\). Specifically, if \(e\) is an outgoing edge of some source node \(\sigma_i\), then \(\tilde{u}_{e} = \theta_e(\mathbf{x}_i)+z_e\); otherwise,
\[ \tilde{u}_{e} = \theta_e\!\left( \tilde{g}_{\operatorname{In}(\operatorname{tail}(e))}(\mathbf{x}_S, \mathbf{z})\right) +z_e . \]

Let \(\tau\) be a nonnegative integer. In the robust setting, the sink node \(\rho\) is required to compute \(f\) with zero error even when up to \(\tau\) edges are corrupted. This setting is referred to as the robust network function computation model, denoted by \((\mathcal{N}, f, \tau)\). The \((k,n)\) network code \(\mathcal{C}\) is said to be feasible for the model \((\mathcal{N}, f, \tau)\) if for all source messages \(\mathbf{x}_S \in \mathcal{A}^{ks}\) and all error vectors \(\mathbf{z} \in (\mathcal{B}^n)^{|\mathcal{E}|}\) with \(\operatorname{wt}_H(\mathbf{z}) \leq \tau\), where \(\operatorname{wt}_H(\mathbf{z})=|\operatorname{supp}(\mathbf{z})|\) and \(\operatorname{supp}(\mathbf{z})=\{e\in\mathcal{E}: z_e \neq \mathbf{0}\}\), we have
\[ \phi(\tilde{g}_{\operatorname{In}(\rho)}(\mathbf{x}_{S},\mathbf{z}))= f(\mathbf{x}_{S}). \]
Equivalently, we say that the code \(\mathcal{C}\) can compute \(f\) against \(\tau\) errors, and we call \(\frac{k}{n} \log_{|\mathcal{B}|}|\mathcal{A}|\) an achievable robust computing rate for this model.

A nonnegative real number \(r\) is called achievable for the model \((\mathcal{N}, f, \tau)\) if for every \(\epsilon >0\), there exists a \((k,n)\) network code that is feasible such that
\[ \frac{k}{n}\log_{|\mathcal{B}|}|\mathcal{A}| >r-\epsilon. \]
The robust computing rate region for the model \((\mathcal{N}, f,\tau)\) is defined as 
\[ \mathcal{R}(\mathcal{N},f,\tau) = \{r:r \ \text{is achievable for}\ (\mathcal{N},f,\tau)\}, \]
which is closed and bounded. The robust computing capacity of the network \(\mathcal{N}\) with target function \(f\) and the error-tolerant capability \(\tau\) is defined as
\[ C(\mathcal{N},f,\tau) \triangleq \max \{r: r\in \mathcal{R}(\mathcal{N},f,\tau)\}. \]
It is readily seen that when \(\tau = 0\), \(C(\mathcal{N},f,0)= C(\mathcal{N},f)\). For simplicity and without loss of generality, we assume throughout this paper that \(\mathcal{A} = \mathcal{B}\). Under this assumption, the computing rate simplifies to \(k/n\).

\subsection{Linear Network Coding}

A \((k,n)\) network code \(\mathcal{C}=\{\theta_e : e \in \mathcal{E}; \phi\}\) over \(\mathbb{F}_q\) is called linear if the local encoding function \(\theta_e\) is linear for each edge \(e\in\mathcal{E}\). Given the source message vector \(\mathbf{x}_S\in\mathbb{F}_q^{ks}\) and the error vector \(\mathbf{z}\in\mathbb{F}_q^{n|\mathcal{E}|}\), the message transmitted over edge \(e\) is
\[ \tilde{g}_e(\mathbf{x}_S, \mathbf{z}) = (\mathbf{x}_S, \mathbf{z}) \tilde{f}_e, \]
where the \((ks + n|\mathcal{E}|)\times n\) matrix \(\tilde{f}_e\) over \(\mathbb{F}_q\) is referred to as the extended global encoding vector of \(e\). The submatrix consisting of the first \(ks\) rows of \(\tilde{f}_e\) yields the global encoding vector \(f_e\).

Let \(\mathbf{y}_{\operatorname{In}(\rho)}\) denote the vector received at the sink node \(\rho\). Define the global encoding matrix
\[ F \triangleq \big(f_e : e \in \operatorname{In}(\rho)\big). \]
It follows that
\begin{equation}\label{eq: F and G}
\begin{split}
\mathbf{y}_{\operatorname{In}(\rho)}
&= (\mathbf{x}_S, \mathbf{z}) \cdot \big(\tilde{f}_e : e \in \operatorname{In}(\rho)\big) \\
&= (\mathbf{x}_S, \mathbf{z}) \begin{pmatrix} F \\ G \end{pmatrix} \\
&= \mathbf{x}_S F + \mathbf{z} G.
\end{split}
\end{equation}
For a target function \(f\) over \(\mathbb{F}_q\), a \((k,n)\) linear network code \(\mathcal{C}\) is said to be capable of computing \(f\) while being robust against \(\tau\) link errors if
\[ \mathbf{x}_S F + \mathbf{z} G \neq \mathbf{x}_{S}' F + \mathbf{z}' G \]
for all \(\mathbf{x}_S, \mathbf{x}_{S}' \in \mathbb{F}_q^{ks}\) and \(\mathbf{z}, \mathbf{z}' \in \mathbb{F}_q^{n|\mathcal{E}|}\) satisfying \(f(\mathbf{x}_S)\neq f(\mathbf{x}_S')\) and \(\operatorname{wt}_H(\mathbf{z}),\operatorname{wt}_H(\mathbf{z}') \leq \tau\).

A \((k,n)\) linear network code is said to be scalar if \(n=1\), i.e., each edge transmits an element from \(\mathbb{F}_q\). Specifically, the message transmitted over edge \(e\) takes the form
\begin{equation*}
u_e =
\begin{cases}
\displaystyle \sum_{j=1}^{k} x_{i,j} k_{(i,j),e}, & \text{if } \operatorname{tail}(e) = \sigma_i \text{ for some } i; \\[1.5em]
\displaystyle \sum_{d\in \operatorname{In}(\operatorname{tail}(e))} u_d k_{d,e}, & \text{otherwise},
\end{cases}
\end{equation*}
where \(k_{(i,j),e}, k_{d,e} \in \mathbb{F}_q\) are called local encoding coefficients. By definition, \(k_{(i,j),e} = 0\) if \(e\) is not an outgoing edge of \(\sigma_i\), and \(k_{d,e} = 0\) if \(e\) is not an outgoing edge of \(\operatorname{head}(d)\). Let
\[ K \triangleq (k_{d,e})_{d\in\mathcal{E},e\in\mathcal{E}} \]
be the transfer matrix of the scalar linear network code \(\mathcal{C}\), and let the source encoding matrix be
\[
B_S \triangleq \begin{bmatrix}
(k_{(1,j_1),e})_{j_1\in[k],e\in\mathcal{E}}\\
(k_{(2,j_2),e})_{j_2\in[k],e\in\mathcal{E}}\\
\vdots \\
(k_{(s,j_s),e})_{j_s\in[k],e\in\mathcal{E}}
\end{bmatrix}.
\]
Since the network is acyclic, we have
\[
    \big(\tilde{f}_e : e \in \mathcal{E}\big)= \begin{bmatrix}
        B_S \cdot (I - K)^{-1} \\
                  (I - K)^{-1} 
    \end{bmatrix}.
\]
For any subset of edges \(E \subseteq \mathcal{E}\), let \(A_E = (a_{d,e})_{d\in\mathcal{E},e\in E}\) where
\[
a_{d,e}=
\begin{cases}
1, & \text{if } d = e; \\
0, & \text{otherwise}.
\end{cases}
\]
Then, the matrices \(F\) and \(G\) can be expressed as \(F = B_S \cdot (I - K)^{-1} A_{\operatorname{In}(\rho)}\) and \(G=(I - K)^{-1} A_{\operatorname{In}(\rho)}\).

\section{Cut-Set Upper Bounds for Vector-Linear Target Functions}
\label{sec:3}

A target function $f$ is called vector-linear if it can be expressed as
\[  f(x_{1},x_{2},\cdots,x_{s})= (x_{1},x_{2},\cdots,x_{s})\cdot T
\]
where $x_{i}\in \mathbb{F}_{q}$ is the source message generated by the source node $\sigma_{i}$, and $T$ is an $s\times l$ matrix over $\mathbb{F}_{q}$. Consequently, we have $\mathcal{A}=\mathcal{B}=\mathbb{F}_{q}$ and $\mathcal{O}=\mathbb{F}_{q}^{l}$. Since  $f$ is fully determined by its coefficient matrix $T$, we denote the (robust) network function computation model by \((\mathcal{N}, T)\) and \((\mathcal{N}, T, \tau)\), as well as the (robust) computing capacity by \(C(\mathcal{N}, T)\) and \(C(\mathcal{N}, T, \tau)\), respectively. Vector-linear functions form a highly significant class of target functions, and this section focuses exclusively on this class. We will provide two upper bounds on $C(\mathcal{N},T)$ and two upper bounds on $C(\mathcal{N},T,\tau)$. Furthermore, we investigate the tightness of these bounds and demonstrate that they are tight in certain cases. Our approach is based on analyzing the equivalence relations introduced in \cite{HTYG2018, GYYL2019}, and on constructing suitable sets of source messages according to these equivalence relations.

Without loss of generality, we assume that the matrix $T$ has full column rank and that no row of $T$ is identically zero. If $T$ does not have full column rank, we can replace $T$ with a matrix \(T'\) whose columns form a basis of the column space of $T$. The sink node then only needs to slightly modify its decoding function. Thus, a network code feasible for the model \((\mathcal{N}, T', \tau)\) is also feasible for \((\mathcal{N}, T, \tau)\), and vice versa. Therefore, \(C(\mathcal{N}, T, \tau) = C(\mathcal{N}, T', \tau)\). On the other hand, if some row of $T$ is identically zero, the corresponding source node does not affect the target function and can be removed from the network without changing the capacity.

\subsection{Equivalence Relations and Existing Upper Bounds}
 
In this subsection, we first introduce some notation and definitions that will be used later in this paper, and then review the upper bounds established in \cite{HTYG2018} and \cite{GYYL2019}.

For two nodes $u,v \in \mathcal{V}$, we say that $u$ is separated from $v$, if there exists no directed path from $u$ to $v$ in $\mathcal{G}$. For any set of edges \(C \subseteq \mathcal{E}\), define
\begin{align*}
I_C &= \{\sigma \in S : \sigma \text{ is separated from } \rho \text{ upon deleting the edges in } C\}, \\
K_C &= \{\sigma \in S : \text{there exists a directed path from } \sigma \text{ to } \rho \text{ containing at least one edge in } C\}.
\end{align*}
With the assumption that there exists a directed path from every node to the sink node, $I_{C}$ is a subset of $K_{C}$, i.e., $I_{C} \subseteq K_{C}$. We denote $K_{C} \setminus I_{C}$ by $J_{C}$. An edge set $C$ is called a cut of the network if $I_{C} \neq \varnothing$. Let $\Lambda(\mathcal{N})$ be the collection of all cut sets of the network $\mathcal{N}$, i.e., 
\[ \Lambda(\mathcal{N}) \triangleq \{C \subseteq \mathcal{E} : I_{C} \neq \varnothing \}. \]
In particular, a cut set $C$ with $I_{C}=S$ is said to be a global cut set of the network. 

For a source message vector $\mathbf{x}_{S} \in \mathcal{A}^{ks}$ and a subset $I \subseteq S$, denote by $\mathbf{x}_{I}$ the punctured vector obtained from $\mathbf{x}_{S}$ by deleting the coordinates in $S\setminus I$ . 

\begin{definition}\label{def:equivalence relation 1}
Consider two disjoint sets  \(I, J \subseteq S\) and a fixed vector \(\mathbf{a}_{J} \in \mathcal{A}^{k|J|}\). For any \(\mathbf{b}_{I}, \mathbf{b}_{I}^{\prime} \in \mathcal{A}^{k|I|}\), we say that  \(\mathbf{b}_{I}\) and \(\mathbf{b}_{I}^{\prime}\) are \(\left(I, J, \mathbf{a}_{J}\right)\)-equivalent if, for all \(\mathbf{d} \in \mathcal{A}^{k|S\setminus(I\cup J)|}\),
\[
f\left(\mathbf{b}_{I}, \mathbf{a}_{J}, \mathbf{d}\right)=f\left(\mathbf{b}_{I}^{\prime}, \mathbf{a}_{J}, \mathbf{d}\right).
\]
\end{definition}

Note that the equivalence relation defined above depends only on the target function \(f\) and is independent of the network \(\mathcal{N}\). For any cut set $C \in \Lambda(\mathcal{N})$, fix $\mathbf{a}_{J_{C}} \in \mathcal{A}^{k|J_{C}|}$, and let $W_{C, f}^{\mathbf{a}_{J_{C}}}$ be the number of $(I_{C},J_{C},\mathbf{a}_{J_{C}})$-equivalent classes with respect to $f$. Since $K_{C} = I_{C} \cup J_{C}$, and by the definition of $K_{C}$, no directed path exists from any source node in $S\setminus (I_{C} \cup J_{C})$ to any edge in $C$. Thus, $g_{C}(\mathbf{x}_{S})$ is fully determined by $\mathbf{x}_{I_{C}}$ and $\mathbf{x}_{J_{C}}$, i.e., $g_{C}(\mathbf{x}_{S})=g_{C}(\mathbf{x}_{I_{C}},\mathbf{x}_{J_{C}})$.

Consider a $(k,n)$ network code with global encoding functions $\{g_{e}:e\in \mathcal{E}\}$ that is feasible for the model \((\mathcal{N}, f)\). It has been proved in \cite{HTYG2018} that if $\mathbf{b}_{I_{C}}$ and $\mathbf{b}_{I_{C}}^{\prime}$ are not $\left(I_{C}, J_{C}, \mathbf{a}_{J_{C}}\right)$-equivalent, then
\begin{align}\label{eq:inequality huang}
g_{C}\left(\mathbf{b}_{I_{C}}, \mathbf{a}_{J_{C}}\right) \neq g_{C}\left(\mathbf{b}_{I_{C}}^{\prime}, \mathbf{a}_{J_{C}}\right). 
\end{align}
Thus
\[ |\mathcal{A}|^{n|C|} \geq W_{C, f}^{\mathbf{a}_{J_{C}}}. \]
Furthermore
\begin{align}\label{eq: inequality of number}
    |\mathcal{A}|^{n|C|} \geq \max _{\mathbf{a}_{J_{C}} \in \mathcal{A}^{k\left|J_{C}\right|}} W_{C, f}^{\mathbf{a}_{J_{C}}}.
\end{align}
When $k=1$, we denote by $w_{C,f}$ the maximum value of $W_{C, f}^{\mathbf{a}_{J_{C}}}$ over all possible $\mathbf{a}_{J_{C}} \in \mathcal{A}^{\left|J_{C}\right|}$. Hence 
\begin{align}\label{eq:max equivalence}
    \max _{\mathbf{a}_{J_{C}} \in \mathcal{A}^{k\left|J_{C}\right|}} W_{C, f}^{\mathbf{a}_{J_{C}}} = w_{C,f}^{k}.
\end{align} 

Combining \eqref{eq: inequality of number} and \eqref{eq:max equivalence}, we state the following cut-set bound on the computing capacity proposed in \cite{HTYG2018} for arbitrary networks and target functions.

\begin{lemma}\label{lem:upper bound of huang}[{\cite{HTYG2018}, Theorem 1}]
Consider a network  $\mathcal{N}$ and a target function $f$. Then
\begin{align}\label{eq:upper bound of huang}
 C(\mathcal{N}, f) \leq \min _{C \in \Lambda(\mathcal{N})} \frac{|C|}{\log _{|\mathcal{A}|} w_{C, f}} .
\end{align}  
\end{lemma}

In \cite{GYYL2019}, Guang et al. gave an improved upper bound on the computing capacity by considering strong partitions of a cut set. To review this bound, we firstly define the strong partition of a cut set. Let $C\in \Lambda(\mathcal{N})$ be a cut set and $\mathcal{P}_{C}=\left\{C_{1}, C_{2}, \cdots, C_{m}\right\}$ be a partition of $C$. We say that $\mathcal{P}_{C}$ is a strong partition of $C$ if it satisfies
\begin{itemize}
    \item $I_{C_{i}} \neq \varnothing$, for all $ 1 \leq i \leq m$;
    \item $I_{C_{i}} \cap K_{C_{j}}=\varnothing$, for all $ 1 \leq i, j \leq m$ with $i \neq j$.
\end{itemize}

Similarly, we state an equivalent relation.

\begin{definition}\label{def:equivalence class}
    Let $I, J$ be two disjoint subsets of $S$. Let $I_{i}$, $i=1,2, \cdots, m$, be $m$ disjoint subsets of $I$, and let $L=   I \setminus\left(\bigcup_{i=1}^{m} I_{i}\right)$. For given  $\mathbf{a}_{J} \in \mathcal{A}^{k|J|}$ and $\mathbf{a}_{L} \in \mathcal{A}^{k|L|}$, we say that $\mathbf{b}_{I_{i}}$ and  $\mathbf{b}_{I_{i}}^{\prime}$ in  $\mathcal{A}^{k\left|I_{i}\right|}$ are $\left(I_{i}, \mathbf{a}_{L}, \mathbf{a}_{J}\right)$-equivalent if for each $\mathbf{c}_{I_{j}} \in \mathcal{A}^{k\left|I_{j}\right|}$ with $1 \leq j \leq m$ and $j \neq i$, the vectors
\[
\left(\mathbf{b}_{I_{i}}, \mathbf{a}_{L},\left\{\mathbf{c}_{I_{j}} \mid 1 \leq j \leq m, j \neq i\right\}\right) \in \mathcal{A}^{k|I|}
\]
and
\[
\left(\mathbf{b}_{I_{i}}^{\prime}, \mathbf{a}_{L},\left\{\mathbf{c}_{I_{j}} \mid 1 \leq j \leq m, j \neq i\right\}\right) \in \mathcal{A}^{k|I|}
\]
are $\left(I, J, \mathbf{a}_{J}\right)$-equivalent.  
\end{definition}

For any cut set $C\in \Lambda(\mathcal{N})$ with a strong partition $\mathcal{P}_{C}=\{C_{1},C_{2},\cdots,C_{m}\}$, let $I=I_{C}$, $J=J_{C}$ and $I_{i}=I_{C_{i}}$ for all $i \in [m]$ in Definition \ref{def:equivalence class}. Fix $\mathbf{a}_{L} \in \mathcal{A}^{k|L|}$, $\mathbf{a}_{J} \in \mathcal{A}^{k|J|}$ and an $(I,J,\mathbf{a}_{J})$-equivalence class $cl[\mathbf{a}_{J}]$. Consider the set $\mathbb{N}( \mathbf{a}_{L}, cl[\mathbf{a}_{J}])$, defined as
\begin{equation*}
    \begin{split}
     \mathbb{N}( \mathbf{a}_{L}, cl[\mathbf{a}_{J}]) \triangleq   \{(cl_{I_{1}},\cdots,cl_{I_{m}})&|\ cl_{I_{i}} \text{ is an } (I_{i}, \mathbf{a}_{L},\mathbf{a}_{J})\text{-equivalence class}, \\
&\text{and}\ \langle cl_{I_{1}},\cdots,cl_{I_{m}},\mathbf{a}_{L}\rangle \subseteq cl[\mathbf{a}_{J}]\}
    \end{split}
\end{equation*} 
where 
\begin{equation*}
\begin{split}
\langle cl_{I_{1}},cl_{I_{2}},\cdots,cl_{I_{m}},\mathbf{a}_{L} \rangle \triangleq 
\{(\mathbf{b}_{I_{1}},\mathbf{b}_{I_{2}}, \cdots,\mathbf{b}_{I_{m}},\mathbf{a}_{L})\mid \mathbf{b}_{I_{i}} \in cl_{I_{i}},1 \leq i \leq m\}.    
\end{split}
\end{equation*}

If \(\mathbf{b}_{I_i} \in cl_{I_i}\) for \(1 \le i \le m\), the vector \((\mathbf{b}_{I_1}, \dots, \mathbf{b}_{I_m})\) is said to be induced by \((cl_{I_1}, \dots, cl_{I_m})\). Any two vectors induced by two different elements of the set $\mathbb{N}( \mathbf{a}_{L}, cl[\mathbf{a}_{J}])$ are not $(I_{i},\mathbf{a}_{L},\mathbf{a}_{J})$-equivalent for some $i \in [m]$. Denote by $N(\mathbf{a}_{L},cl[\mathbf{a}_{J}])$ the size of the set $\mathbb{N}( \mathbf{a}_{L}, cl[\mathbf{a}_{J}])$. Recall that by the definition of the strong partition, $g_{C_{i}}(\mathbf{x}_{S})$ is fully determined by $\mathbf{x}_{I_{i}}$, $\mathbf{x}_{L}$ and $\mathbf{x}_{J}$ for each $1\leq i\leq m$. 
 
Consider a $(k,n)$ network code $\{g_{e}:e \in \mathcal{E}\}$ that is feasible for the model \((\mathcal{N}, f)\). It has been proved in \cite{GYYL2019} that for each $1\leq i\leq m$ and any two vectors $\mathbf{b}_{I_{i}}$ and $\mathbf{b}_{I_{i}}^{\prime}$ in $\mathcal{A}^{k|I_{i}|}$ that are not $(I_{i},\mathbf{a}_{L}, \mathbf{a}_{J})$-equivalent, it must hold that
\begin{align}\label{eq:strong partiton}
 g_{C_{i}}(\mathbf{b}_{I_{i}}, \mathbf{a}_{L}, \mathbf{a}_{J}) \neq g_{C_{i}}(\mathbf{b}_{I_{i}}^{\prime}, \mathbf{a}_{L}, \mathbf{a}_{J}).
\end{align}
Let
\[ N(cl[\mathbf{a}_{J}]) \triangleq \max_{\mathbf{a}_{L} \in \mathcal{A}^{k|L|}} N(\mathbf{a}_{L},cl[\mathbf{a}_{J}]). \]
Combining \eqref{eq:inequality huang} with the above argument, we obtain
\[  |\mathcal{A}|^{n|C|} \geq \sum_{\text{all}\  cl[\mathbf{a}_{J}]} N(cl[\mathbf{a}_{J}]). \]
Further, let
\[N_{C}(\mathcal{P}_{C}) \triangleq \max_{\mathbf{a}_{J} \in \mathcal{A}^{k|J|}} \sum_{\text{all}\  cl[\mathbf{a}_{J}]} N(cl[\mathbf{a}_{J}]).\]
When $k=1$, we denote by $n_{C,f}$ the maximum value of $N_{C}(\mathcal{P}_{C})$ over all possible strong partitions of the cut set $C$. Then
$ \max_{\text{all}\ \mathcal{P}_{C}} N_{C}(\mathcal{P}_{C}) = n_{C,f}^{k}
$.
Thus,
\[ |\mathcal{A}|^{n|C|} \geq n_{C,f}^{k}. \]

We state the improved cut-set bound presented in \cite{GYYL2019}.

\begin{lemma}\label{lem: upper bound of guang}[{\cite{GYYL2019}, Theorem 2}]
Consider a network $\mathcal{N}$ and a target function $f$. Then
\begin{align}\label{eq: upper bound of guang}
C(\mathcal{N}, f) \leq \min _{C \in \Lambda(\mathcal{N})} \frac{|C|}{\log _{|\mathcal{A}|} n_{C, f}} .
\end{align}
\end{lemma} 

\subsection{Upper Bounds on \(C(\mathcal{N}, T)\)}

In this subsection, we focus on vector-linear target functions and present two upper bounds on the computing capacity. By analyzing the equivalence relations in Definition~\ref{def:equivalence relation 1} and Definition~\ref{def:equivalence class}, we show that whether two vectors are equivalent can be directly determined by the coefficient matrix \(T\). Combining this with matrix properties, we obtain the two bounds.

\begin{lemma}\label{lem:equiv_classes}
Let \(\mathcal{N}\) be a network and \(f(\mathbf{x}) = \mathbf{x} \cdot T\) be a vector-linear target function. Then for any cut set \(C \in \Lambda(\mathcal{N})\),
\[
w_{C,f} = q^{\operatorname{Rank}(T_{I_{C}})},
\]
where for a subset \(I \subseteq S\), $T_{I}$ denotes the submatrix of $T$ consisting of the rows indexed by the source nodes in $I$.
\end{lemma}

\begin{proof}
For any cut set \(C \in \Lambda(\mathcal{N})\), fix \(\mathbf{a}_{J_{C}} \in \mathbb{F}_{q}^{|J_{C}|}\). By the definition of \((I_{C},J_{C},\mathbf{a}_{J_{C}})\)-equivalence relation, two vectors \(\mathbf{b}_{I_{C}}, \mathbf{b}'_{I_{C}} \in \mathbb{F}_{q}^{|I_{C}|}\) are equivalent if and only if
\[
\mathbf{b}_{I_{C}} \cdot T_{I_{C}} = \mathbf{b}'_{I_{C}} \cdot T_{I_{C}}.
\]
Thus, the number of \((I_{C},J_{C},\mathbf{a}_{J_{C}})\)-equivalence classes is $q^{\operatorname{Rank}(T_{I_{C}})}$. Since this number is independent of the choice of \(\mathbf{a}_{J_{C}}\), the maximum number of \((I_{C},J_{C},\mathbf{a}_{J_{C}})\)-equivalence classes over all possible \(\mathbf{a}_{J_{C}} \in \mathbb{F}_{q}^{|J_{C}|}\) remains \(q^{\operatorname{Rank}(T_{I_{C}})}\). That is
\[ w_{C,f} = q^{\operatorname{Rank}(T_{I_{C}})}. \] 
This completes the proof.
\end{proof}

Combining Lemma~\ref{lem:upper bound of huang} and Lemma~\ref{lem:equiv_classes}, we obtain the following upper bound on the computing capacity for vector-linear target functions.

\begin{theorem}\label{thm: upper bound 1 of vector linear}
Consider a network $\mathcal{N}$ and a vector-linear target function $f(\mathbf{x})=\mathbf{x} \cdot T$. Then
\[
C(\mathcal{N}, T) \leq \min _{C \in \Lambda(\mathcal{N})} \frac{|C|}{\operatorname{Rank}(T_{I_{C}})} .
\]
\end{theorem}

Next, we demonstrate a special case where this upper bound is tight.

\begin{corollary}\label{2}
When \(T\) has only one column, i.e., \(l=1\), we have
\[
C(\mathcal{N},T)=C_{\min},
\]
where 
\[C_{\min}\triangleq \min_{C\in \Lambda(\mathcal{N})}|C|.\]
\end{corollary}

\begin{proof}
When \(l=1\), \(\operatorname{Rank}(T_{I_{C}})=1\) for every \(C \in \Lambda(\mathcal{N})\). Theorem~\ref{thm: upper bound 1 of vector linear} then gives \(C(\mathcal{N},T)\leq C_{\min}\). 

Conversely, consider the reverse network of \(\mathcal{N}\). Reversing a rate-\(C_{\min}\) linear network code for the single-source multicast problem yields a feasible linear network code \(\mathcal{C}\) for the model \((\mathcal{N}, f)\), where \(f\) is the algebraic sum. By applying a linear transformation at the source nodes to \(\mathcal{C}\), we obtain a rate-\(C_{\min}\) feasible linear network code for the model \((\mathcal{N}, T)\). Thus, \(C(\mathcal{N},T)\geq C_{\min}\). Combined with the upper bound, this yields
\[
C(\mathcal{N},T)=C_{\min}.
\]
\end{proof}

\begin{lemma}\label{lem:n_C_f}
Let \(\mathcal{N}\) be a network and \(f(\mathbf{x}) = \mathbf{x} \cdot T\) be a vector-linear target function. For any cut set \(C \in \Lambda(\mathcal{N})\), we have  
\[
n_{C,f} = q^{\max_{\mathcal{P}_C} R_T(\mathcal{P}_C)},
\]
where the maximum is taken over all strong partitions \(\mathcal{P}_C\) of \(C\). For a given strong partition \(\mathcal{P}_C = \{C_1, \dots, C_m\}\) of \(C\), define \(I \triangleq I_C\), \(I_i \triangleq I_{C_i}\) for \(i \in [m]\), and \(I_{\mathcal{P}_C} \triangleq \bigcup_{i=1}^m I_i\). Then,
\[
R_T(\mathcal{P}_C) \triangleq \operatorname{Rank}(T_I) + \sum_{i=1}^m \operatorname{Rank}(T_{I_i}) - \operatorname{Rank}(T_{I_{\mathcal{P}_C}}).
\]
\end{lemma}

\begin{proof}
Fix an arbitrary cut set \(C \in \Lambda(\mathcal{N})\) and an arbitrary strong partition \(\mathcal{P}_C = \{C_1, \dots, C_m\}\) of \(C\). Let \(J = J_C\), and \(L = I \setminus I_{\mathcal{P}_C}\). By the definition of the strong partition, \(I\) can be decomposed as the disjoint union 
\[I = I_1 \cup \dots \cup I_m \cup L.
\]

Fix \(\mathbf{a}_J \in \mathbb{F}_{q}^{|J|}\). By the proof of Lemma \ref{lem:equiv_classes}, the number of \((I,J,\mathbf{a}_J)\)-equivalence classes is \(q^{\operatorname{Rank}(T_{I})}\). Define the map \(\phi: \mathbb{F}_{q}^{|I|} \to \mathbb{F}_{q}^l\) by \(\phi(\mathbf{y}) = \mathbf{y} \cdot T_{I}\). Then \(\phi\) establishes a one-to-one correspondence between its image and \((I,J,\mathbf{a}_J)\)-equivalence classes.

Further fix \(\mathbf{a}_L \in \mathbb{F}_{q}^{|L|}\). For each \(i \in [m]\), by the definition of \((I_i, \mathbf{a}_L, \mathbf{a}_J)\)-equivalence relation, two vectors \(\mathbf{b}_{I_i}, \mathbf{b}'_{I_i} \in \mathbb{F}_q^{|I_i|}\) are equivalent if and only if
\[
\mathbf{b}_{I_i} \cdot T_{I_i} = \mathbf{b}'_{I_i} \cdot T_{I_i}.
\]
Hence, the number of \((I_i, \mathbf{a}_L, \mathbf{a}_J)\)-equivalence classes is \(q^{\operatorname{Rank}(T_{I_i})}\), and the size of each equivalence class is 
\[q^{|I_i| - \operatorname{Rank}(T_{I_i})}.\] 
Similarly, define the map \(\phi_i: \mathbb{F}_{q}^{|I_i|} \to \mathbb{F}_{q}^l\) by \(\phi_i(\mathbf{y}) = \mathbf{y} \cdot T_{I_i}\). Then \(\phi_i\) establishes a one-to-one correspondence between its image and \((I_i, \mathbf{a}_L, \mathbf{a}_J)\)-equivalence classes.

Given an \(cl[\mathbf{a}_J]\), let 
\[\mathbf{d} = \phi(y) - \mathbf{a}_L \cdot T_L,\] 
where \(y \in cl[\mathbf{a}_J]\). We compute \(N(\mathbf{a}_L, cl[\mathbf{a}_J])\) as
\begin{align}
&N(\mathbf{a}_{L}, cl[\mathbf{a}_{J}]) \notag\\ =& \left|\left\{\left(cl_{I_{1}}, \cdots, cl_{I_{m}}\right) \mid \langle cl_{I_{1}}, \cdots, cl_{I_{m}}, \mathbf{a}_{L}\rangle \subseteq cl[\mathbf{a}_{J}]\right\}\right| \nonumber \\ 
=& \left|\left\{\left(cl_{I_{1}}, \cdots, cl_{I_{m}}\right) \mid \phi_{1}(cl_{I_{1}})+ \cdots+ \phi_{m}(cl_{I_{m}})= \mathbf{d}\right\}\right| \nonumber\\ 
=& \frac{\left|\left\{\left(\mathbf{x}_{I_{1}}, \cdots, \mathbf{x}_{I_{m}}\right) \mid \mathbf{x}_{I_{1}} \cdot T_{I_{1}} + \cdots+ \mathbf{x}_{I_{m}} \cdot T_{I_{m}}= \mathbf{d}\right\}\right|}{\prod_{i=1}^{m} |cl_{I_{i}}|}, \label{eq:partition}
\end{align}
where \(\phi_{i}(cl_{I_{i}}) \triangleq \phi_{i}(y)\) for any \(y \in cl_{I_{i}}\). Equation \eqref{eq:partition} holds because, for each \(i \in [m]\), the \((I_{i}, \mathbf{a}_{L}, \mathbf{a}_{J})\)-equivalence classes form a partition of \(\mathbb{F}_{q}^{|I_{i}|}\) into subsets of equal size.

We now distinguish two cases according to whether \(\mathbf{d}\) lies in the row space of \(T_{I_{\mathcal{P}_C}}\).

\begin{itemize}
\item 1) If \(\mathbf{d} \notin \langle T_{I_{\mathcal{P}_C}}\rangle\), the numerator in \eqref{eq:partition} is zero, so
    \[
    N(\mathbf{a}_L, cl[\mathbf{a}_J]) = 0.
    \]
\item 2) If \(\mathbf{d} \in \langle T_{I_{\mathcal{P}_C}} \rangle\), then the numerator is
\[
\left|\left\{\mathbf{x} \in \mathbb{F}_{q}^{|I_{\mathcal{P}_C}|} \mid \mathbf{x} \cdot T_{I_{\mathcal{P}_{C}}} =\mathbf{d}\right\}\right| = q^{|I_{\mathcal{P}_C}|-\operatorname{Rank}(T_{I_{\mathcal{P}_C}})},
\]
and the denominator is
\[
\prod_{i=1}^m |cl_{I_i}|
=\prod_{i=1}^m q^{|I_i|-\operatorname{Rank}(T_{I_i})}
=q^{|I_{\mathcal{P}_C}|-\sum_{i=1}^m \operatorname{Rank}(T_{I_i})}.
\]
Therefore,
\[
N(\mathbf{a}_L, cl[\mathbf{a}_J]) = q^{\sum_{i=1}^m \operatorname{Rank}(T_{I_i})-\operatorname{Rank}(T_{I_{\mathcal{P}_C}})}.
\]
\end{itemize}

Since for any \((I, J, \mathbf{a}_J)\)-equivalence class \(cl[\mathbf{a}_J]\), one can always find \(\mathbf{a}_L\in \mathbb{F}_{q}^{|L|}\) such that \(\mathbf{d} \in \langle T_{I_{\mathcal{P}_C}} \rangle\), we have
\begin{align*}
 N(cl[\mathbf{a}_J])=\max_{\mathbf{a}_L\in \mathbb{F}_{q}^{|L|}} N(\mathbf{a}_L,cl[\mathbf{a}_J]) 
 =  q^{\sum_{i=1}^m \operatorname{Rank}(T_{I_i})-\operatorname{Rank}(T_{I_{\mathcal{P}_C}})}.
\end{align*}
This value is independent of \(\mathbf{a}_J\) and the choice of \(cl[\mathbf{a}_J]\). Let 
\[R_T(\mathcal{P}_C) = \operatorname{Rank}(T_{I}) + \sum_{i=1}^m \operatorname{Rank}(T_{I_i}) - \operatorname{Rank}(T_{I_{\mathcal{P}_C}}).\]
Then
\[
N_{C}(\mathcal{P}_C) =\max_{\mathbf{a}_J\in \mathbb{F}_{q}^{|J|}} \sum_{\text{all }cl[\mathbf{a}_J]} N(cl[\mathbf{a}_J])
=q^{R_T(\mathcal{P}_C)}.
\]
Thus
\[
n_{C,f}=\max_{\mathcal{P}_C}N_{C}(\mathcal{P}_C)
=q^{\max_{\mathcal{P}_C} R_T(\mathcal{P}_C)}.
\]
\end{proof}

Combining Lemma~\ref{lem: upper bound of guang} and Lemma~\ref{lem:n_C_f}, we obtain the following upper bound on the computing capacity.

\begin{theorem}\label{thm: upper bound 2 of vector linear}
Consider a network \(\mathcal{N}\) and a vector-linear target function \(f(\mathbf{x})=\mathbf{x} \cdot T\). Then
\[
C(\mathcal{N}, T) \leq \min _{C \in \Lambda(\mathcal{N})} \frac{|C|}{\max _{ \mathcal{P}_{C}}R_{T}(\mathcal{P}_{C})},
\]
where \(R_{T}(\mathcal{P}_{C})\) is defined as in Lemma~\ref{lem:n_C_f}.
\end{theorem}

\begin{remark}\label{rem:tightness_dimension}
When \(l=s\), i.e., \(T\) is invertible, it has been shown in \cite{AFKZ2011} that the bound in Theorem \ref{thm: upper bound 2 of vector linear} is tight and can be achieved via routing schemes. For \(l=s-1\), \cite{AF2014} explored the achievability of a computing rate of \(1\), which implies that a linear solution exists if and only if the upper bound in Theorem \ref{thm: upper bound 2 of vector linear} is at least \(1\). However, for \(2 \leq l \leq s-2\), whether this upper bound is tight remains an open problem.
\end{remark}

\subsection{Upper Bounds on \(C(\mathcal{N}, T, \tau)\) and Tightness Analysis}

In this subsection, we further consider the scenario in which communication links may be subject to errors. We first derive a necessary condition for the robust computing capacity \(C(\mathcal{N}, f, \tau)\) to be strictly positive. This condition is then utilized to refine the general upper bound proposed in \cite{WXG2023} for arbitrary target functions. Focusing on vector-linear target functions, we establish two explicit cut-set upper bounds on the robust computing capacity \(C(\mathcal{N}, T, \tau)\). Furthermore, we demonstrate that the derived bounds are tight when the coefficient matrix \(T\) is invertible.

In the robust model \((\mathcal{N}, f, \tau)\), an excessively large error-tolerant capability \(\tau\) can result in the non-existence of any feasible network code. Motivated by this observation, we derive a necessary condition for the robust computing capacity to be strictly positive, which is presented in the following theorem. To this end, for any subset \(I \subseteq S\), we define
\begin{align}\label{eq:definiton of min}
C_{\min}^{I} \triangleq \min\{|C| : C \in \Lambda(\mathcal{N}), I \subseteq I_{C}\}.
\end{align}

\begin{theorem}\label{thm:necessary_condition}
Let \(\mathcal{N}\) be a network and \(f\) be a non-constant target function. If there exists a network code feasible for the model \((\mathcal{N}, f, \tau)\) with a positive computing rate, then
\[
2\tau < C_{\min}^{S}.
\]
\end{theorem}

\begin{proof}                     
Assume for contradiction that $2\tau \ge C_{\min}^{S}$. Since there exists a feasible network code with positive computing rate, let $g_e$ and $\tilde{g}_e$ denote its global and extended global encoding functions of edge $e$, respectively. As $f$ is non-constant, there exist source messages $\mathbf{x}_1,\mathbf{x}_2$ such that $f(\mathbf{x}_1)\neq f(\mathbf{x}_2)$. Let $C^*$ be a global cut set of minimum size, so $|C^*|=C_{\min}^{S}\le 2\tau$.
Since $C^*$ is topologically ordered, we may partition $C^*$ into two disjoint subsets $E_1$ and $E_2$ with $|E_1|\le\tau$, $|E_2|\le\tau$, such that every edge in $E_1$ precedes every edge in $E_2$. This ensures that there is no path from any edge in $E_2$ to any edge in $E_1$.

We construct two error vectors $\mathbf{z}_1$ and $\mathbf{z}_2$ as follows:
\begin{enumerate}
    \item $\mathbf{z}_1$ satisfies $\operatorname{supp}(\mathbf{z}_1)\subseteq E_1$ and $\tilde{g}_{E_1}(\mathbf{x}_1, \mathbf{z}_1) = g_{E_1}(\mathbf{x}_2)$.
    \item $\mathbf{z}_2$ satisfies $\operatorname{supp}(\mathbf{z}_2)\subseteq E_2$ and $\tilde{g}_{E_2}(\mathbf{x}_2, \mathbf{z}_2) = \tilde{g}_{E_2}(\mathbf{x}_1, \mathbf{z}_1)$.
\end{enumerate}
Because no path exists from $E_2$ to $E_1$, the message on $E_1$ is unaffected by errors supported on $E_2$, so $g_{E_1}(\mathbf{x}_2) = \tilde{g}_{E_1}(\mathbf{x}_2, \mathbf{z}_2)$. Combining the equalities above,
\[
\tilde{g}_{C^*}(\mathbf{x}_1, \mathbf{z}_1) = \tilde{g}_{C^*}(\mathbf{x}_2, \mathbf{z}_2).
\]
Since $C^*$ is a global cut set, the message received by the sink node is determined by the message on $C^*$. Hence
\[
\tilde{g}_{\operatorname{In}(\rho)}(\mathbf{x}_1, \mathbf{z}_1) = \tilde{g}_{\operatorname{In}(\rho)}(\mathbf{x}_2, \mathbf{z}_2).
\]
By the feasibility of the code, and $\operatorname{wt}_H(\mathbf{z}),\operatorname{wt}_H(\mathbf{z}')\le\tau$, we have $f(\mathbf{x}_1)=f(\mathbf{x}_2)$, which contradicts $f(\mathbf{x}_1)\neq f(\mathbf{x}_2)$. This completes the proof.
\end{proof}

By incorporating Theorem \ref{thm:necessary_condition} with Theorems III.1 and III.2 in \cite{WXG2023}, we obtain two improved upper bounds on the robust computing capacity for arbitrary target functions. 

\begin{corollary}\label{lem:universal_robust_bound1}
For a network \(\mathcal{N}\) and a non-constant target function \(f\), if $2\tau \ge C_{\min}^{S}$, then $C(\mathcal{N}, f, \tau)=0$; otherwise, 
\[
C(\mathcal{N}, f, \tau) \leq \min_{\substack{C \in \Lambda(\mathcal{N}):\\ |C|>2\tau}} \frac{|C| - 2\tau}{\log_{|\mathcal{A}|} w_{C,f}}.
\]
\end{corollary}

\begin{corollary}\label{lem:universal_robust_bound2}
For a network \(\mathcal{N}\) and a non-constant target function \(f\), if $2\tau \ge C_{\min}^{S}$, then $C(\mathcal{N}, f, \tau)=0$; otherwise, 
\[
C(\mathcal{N}, f, \tau) \leq \min_{\substack{C \in \Lambda(\mathcal{N}):\\ |C|>2\tau}} \frac{|C| - 2\tau}{\log_{|\mathcal{A}|} n_{C,f}}.
\]
\end{corollary}

Next, we focus on vector-linear target functions. In the non-trivial case where \(2\tau < C_{\min}^{S}\), we establish two cut-set upper bounds on the robust computing capacity \(C(\mathcal{N}, T, \tau)\). For completeness, we provide explicit proofs, which rely on constructing a suitable set of source messages based on the coefficient matrix \(T\).

\begin{construction}\label{cst:set of source}
Let \(k\) be a positive integer. For any cut set \(C \in \Lambda(\mathcal{N})\) and any strong partition \(\mathcal{P}_C = \{C_1, \dots, C_m\}\) of \(C\), let
\( I \triangleq I_C\), \(I_i \triangleq I_{C_i} \text{ for } 1 \le i \le m\), \(I_{\mathcal{P}_C} \triangleq \cup_{i=1}^m I_i\), and \( L \triangleq I \setminus I_{\mathcal{P}_C}\).
For each \(i \in [m]\), there exists a subset \(I_i' \subseteq I_i\) such that \(|I_i'| = \operatorname{Rank}(T_{I_i})\) and \(T_{I_i'}\) has full row rank. 

For each vector \(y \in \langle T_{I} \otimes I_{k} \rangle\), where \(\otimes\) denotes the Kronecker product and \(I_k\) is the \(k\times k\) identity matrix, since 
\[
\langle T_{I} \otimes I_{k} \rangle = \langle T_{I_{\mathcal{P}_C}} \otimes I_{k} \rangle + \langle T_{L} \otimes I_{k} \rangle,
\]
there exists a vector \(\mathbf{x}_{L}(y) \in \mathbb{F}_{q}^{k|L|}\) satisfying
\[
y - \mathbf{x}_{L}(y)\cdot(T_{L}\otimes I_{k}) \in \langle T_{I_{\mathcal{P}_C}}\otimes I_{k} \rangle.
\]
Then, we define the set of source message vectors \(S(y)\) as
\begin{equation*}
\begin{split}
S(y) = \Big\{ \mathbf{x} = (\mathbf{x}_{I_1'}, \dots, \mathbf{x}_{I_m'}, \mathbf{x}_{L}, \mathbf{0}) : \ & \mathbf{x}_{I_i'} \in \mathbb{F}_{q}^{k |I_i'|},\\
\mathbf{x}_{L}=\mathbf{x}_{L}(y) \ \text{and}&\  \mathbf{x}\cdot (T\otimes I_{k}) = y \Big\},
\end{split}
\end{equation*}
where \(\mathbf{0}\) denotes the all-zero vector in \(\mathbb{F}_{q}^{k |S\setminus (\bigcup_{i=1}^{m} I_{i}' \cup L)|}\). We construct the set as
\[
S_{C}(\mathcal{P}_C) = \bigcup_{y \in \langle T_{I} \otimes I_{k} \rangle} S(y).
\]
Since the sets \(S(y)\) are pairwise disjoint for distinct \(y\), and for any \(y \in \langle T_{I} \otimes I_{k} \rangle\),
\[
|S(y)| = q^{k\bigl(\sum_{i=1}^m \operatorname{Rank}(T_{I_i}) - \operatorname{Rank}(T_{I_{\mathcal{P}_C}})\bigr)},
\]
we have
\[
|S_{C}(\mathcal{P}_C)| = q^{k\bigl( \operatorname{Rank}(T_{I}) + \sum_{i=1}^m \operatorname{Rank}(T_{I_i}) - \operatorname{Rank}(T_{I_{\mathcal{P}_C}})\bigr)}.
\]
Note that the construction of \(S_{C}(\mathcal{P}_C)\) is not unique, as it depends on the choices of the subsets \(I_i'\) and the vectors \(\mathbf{x}_L(y)\).
\end{construction}

\begin{lemma}\label{lem:distinguishable_messages}
Let \(\mathcal{C} = \{g_e : e \in \mathcal{E}\}\) be a \((k,n)\) network code that is feasible for the model \((\mathcal{N}, T, \tau)\). For any cut set \(C \in \Lambda(\mathcal{N})\) with \(|C| > 2\tau\) and any strong partition \(\mathcal{P}_C\) of \(C\), let \(\tilde{C}\) be the edge set obtained by removing the last \(2\tau\) edges of \(C\) in the topological order. Then, for any two distinct source messages \(\mathbf{x}, \mathbf{x}' \in S_C(\mathcal{P}_C)\), where \(S_C(\mathcal{P}_C)\) is the set constructed in Construction \ref{cst:set of source}, we have
\[
    g_{\tilde{C}}(\mathbf{x}) \neq g_{\tilde{C}}(\mathbf{x}').
\]
\end{lemma}

\begin{proof}
We distinguish two cases.

\medskip
\noindent Case 1: \(\mathbf{x} \in S(y)\) and \(\mathbf{x}' \in S(y')\) with \(y \neq y'\).
In this case,
\[
\mathbf{x} \cdot (T\otimes I_{k}) \neq \mathbf{x}' \cdot (T\otimes I_{k}).
\] 
Suppose for contradiction that \(g_{\tilde{C}}(\mathbf{x}) = g_{\tilde{C}}(\mathbf{x}')\). Then there exist error vectors \(\mathbf{z}, \mathbf{z}'\) satisfying \(\operatorname{supp}(\mathbf{z}), \operatorname{supp}(\mathbf{z}') \subseteq C \setminus \tilde{C}\) and \(\operatorname{wt}_{H}(\mathbf{z}), \operatorname{wt}_{H}(\mathbf{z}') \le \tau\) such that
\[
\tilde{g}_{C}(\mathbf{x}, \mathbf{z}) = \tilde{g}_{C}(\mathbf{x}', \mathbf{z}').
\]
Let \(E = \bigl(\bigcup_{\sigma \in S \setminus I_C} \operatorname{Out}(\sigma)\bigr) \setminus C\). Since both \(\mathbf{x}\) and \(\mathbf{x}'\) are zero on \(S \setminus I_C\), the messages transmitted on \(E\) are identical. Hence, we have
\[
\tilde{g}_{C \cup E}(\mathbf{x}, \mathbf{z}) = \tilde{g}_{C \cup E}(\mathbf{x}', \mathbf{z}').
\]
Since \(C \cup E\) is a global cut and the code \(\mathcal{C}\) is feasible, this implies
\[
\mathbf{x} \cdot (T\otimes I_{k}) = \mathbf{x}' \cdot (T\otimes I_{k}),
\]
a contradiction. Thus, the claim holds in this case.

\medskip
\noindent Case 2: \(\mathbf{x}, \mathbf{x}' \in S(y)\).
In this case, \(\mathbf{x}_{L} = \mathbf{x}'_{L}\), and there exists some \(i \in [m]\) such that \(\mathbf{x}_{I_i'} \neq \mathbf{x}'_{I_i'}\). Combining this with the full row rank property of \(T_{I_{i}'}\otimes I_{k}\), we obtain
\[
(\mathbf{x}_{I_i'}, \mathbf{x}_{L}, \mathbf{0}) \cdot (T\otimes I_{k}) \neq 
(\mathbf{x}'_{I_i'}, \mathbf{x}'_{L}, \mathbf{0}) \cdot (T\otimes I_{k}),
\]
where \(\mathbf{0}\) denotes the all-zero vector in \(\mathbb{F}_{q}^{k |S\setminus (I_{i}'\cup L)|}\).

Therefore, for the source message vectors \((\mathbf{x}_{I_i'}, \mathbf{x}_{L}, \mathbf{0})\) and \((\mathbf{x}'_{I_i'}, \mathbf{x}'_{L}, \mathbf{0})\), applying the similar contradiction argument as in Case 1, we can deduce that they transmit different information on \(\tilde{C}\), i.e.,
\[
    g_{ \tilde{C}}(\mathbf{x}_{I_i'}, \mathbf{x}_{L}, \mathbf{0}) \neq 
    g_{ \tilde{C}}(\mathbf{x}_{I_i'}', \mathbf{x}_{L}', \mathbf{0}). 
\]
By the definition of the strong partition, they transmit the same information on the edge set \(C \setminus C_i\). Therefore, \(C_i \cap \tilde{C} \neq \varnothing\), and the source messages \((\mathbf{x}_{I_i'}, \mathbf{x}_{L}, \mathbf{0})\) and \((\mathbf{x}'_{I_i'}, \mathbf{x}'_{L}, \mathbf{0})\) transmit different information on \(C_i \cap \tilde{C}\).

Since the information transmitted on \(C_{i}\) is completely determined by the source nodes in \(I_{i}\cup (S\setminus I_{\mathcal{P}_{C}})\), we have
\begin{equation*}
\begin{split}
g_{C_i \cap \tilde{C}}(\mathbf{x}) 
= &g_{C_i \cap \tilde{C}}(\mathbf{x}_{I_i'}, \mathbf{x}_{L}, \mathbf{0})\\
\neq &g_{C_i \cap \tilde{C}}(\mathbf{x}'_{I_i'}, \mathbf{x}'_{L}, \mathbf{0}) =g_{C_i \cap \tilde{C}}(\mathbf{x}').
\end{split}
\end{equation*}
Hence, \(g_{\tilde{C}}(\mathbf{x}) \neq g_{\tilde{C}}(\mathbf{x}')\).
\end{proof}

\begin{theorem}\label{thm:robust_bound1}
Let \(\mathcal{N}\) be a network and \(f(\mathbf{x}) = \mathbf{x} \cdot T\) be a vector-linear target function. Let \(\tau\) be a non-negative integer satisfying \(2\tau < C_{\min}^{S}\). Then,
\[
C(\mathcal{N}, T, \tau) \leq \min_{\substack{C \in \Lambda(\mathcal{N}):\\ |C|>2\tau}} \frac{|C| - 2\tau}{\operatorname{Rank}(T_{I_C})}.
\]
\end{theorem}

\begin{proof}
Fix any cut set \(C \in \Lambda(\mathcal{N})\) with \(|C| > 2\tau\). Take the trivial strong partition \(\mathcal{P}_{C}=\{C\}\). According to Construction~\ref{cst:set of source}, we have
\[
|S_{C}(\mathcal{P}_C)| = q^{k \operatorname{Rank}(T_{I_{C}})}.
\]
By Lemma \ref{lem:distinguishable_messages}, distinct source messages in \(S_C(\mathcal{P}_C)\) produce distinct messages on \(\tilde{C}\). Therefore,
\[
|S_{C}(\mathcal{P}_C)| \leq q^{n(|C|-2\tau)}.
\]
Combining the two inequalities yields
\[
\frac{k}{n} \leq \frac{|C| - 2\tau}{\operatorname{Rank}(T_{I_C})}.
\]
Since this inequality holds for every cut \(C\in\Lambda(\mathcal{N})\) with \(|C|>2\tau\), taking the minimum over such cuts gives the upper bound.
\end{proof}

\begin{theorem}\label{thm:robust_bound2}
Let \(\mathcal{N}\) be a network and \(f(\mathbf{x}) = \mathbf{x} \cdot T\) be a vector-linear target function. Let \(\tau\) be a non-negative integer satisfying \(2\tau < C_{\min}^{S}\). Then,
\[
C(\mathcal{N}, T, \tau) \leq \min_{\substack{C \in \Lambda(\mathcal{N}):\\ |C|>2\tau}} \frac{|C| - 2\tau}{\max_{\mathcal{P}_C} R_T(\mathcal{P}_C)},
\]
where \(R_{T}(\mathcal{P}_{C})\) is defined as in Lemma~\ref{lem:n_C_f}.
\end{theorem}

The tightness of the foregoing upper bounds has been partially characterized in prior work. It is shown in \cite{WXG2023} that the upper bound in Corollary \ref{lem:universal_robust_bound1} is tight for computing arbitrary target functions over multi-edge tree networks. Moreover, for \(l=1\) or \(l=s\), the upper bounds in Theorem \ref{thm:robust_bound1} and Theorem \ref{thm:robust_bound2} coincide. As established in \cite{wei2024linear}, provided \(2\tau < C_{\min}\), linear network codes achieve this bound for \(l=1\), and attain the integral part of the upper bound for \(l=s\). In the sequel, we focus on the tightness of the upper bound under the setting \(l=s\).

In particular, when the network \(\mathcal{N}\) satisfies \(C_{\min} = C_{\min}^S\), we can fully characterize the robust computing capacity for scalar linear functions. This result follows directly from Theorems \ref{thm:necessary_condition} and \ref{thm:robust_bound1}, together with \cite[Theorem VI.1]{wei2024linear}.

\begin{corollary}\label{cor:capacity_specified}
Let \(\mathcal{N}\) be a network satisfying \(C_{\min} = C_{\min}^S\), and let \(f(\mathbf{x}) = \mathbf{x} \cdot T\) be a linear function with \(l=1\). Then
\[
C(\mathcal{N}, T, \tau) = \max\{0, C_{\min} - 2\tau\}.
\]
\end{corollary}

When the coefficient matrix \(T\) is an \(s \times s\) invertible matrix, Theorems \ref{thm:robust_bound1} and \ref{thm:robust_bound2} yield
\[
C(\mathcal{N}, T, \tau) \leq \min_{\substack{C \in \Lambda(\mathcal{N}):\\ |C|>2\tau}} \frac{|C| - 2\tau}{|I_{C}|}.
\]
We denote this upper bound by \(\frac{p}{m}\), where \(p\) and \(m\) are positive integers. Substitute each edge of \(\mathcal{G}\) with \(m\) parallel edges to construct a new network \(\mathcal{G}^{m}=(\mathcal{V},\mathcal{E}^{m})\). For any edge set \(E \subseteq \mathcal{E}^{m}\), we define a modified network \(\mathcal{G}_E = (\mathcal{V}_E, \mathcal{E}_E)\) derived from \(\mathcal{G}^{m}\) as follows. Introduce two new nodes \(\sigma_E\) and \(\sigma\). For each edge \(e = (i,j) \in E\), create a node \(i_e\), replace \(e\) by two edges \(e_1 = (i, i_e)\) and \(e_2 = (i_e, j)\), and add an edge \(e' = (\sigma_E, i_e)\). In addition, add \(c = |\operatorname{mincut}(E,\rho)|\) parallel edges \(\{d_j: 1\le j \le c\}\) from \(\sigma\) to \(\sigma_E\); for each \(i\in[s]\), add \(p\) parallel edges \(\{d^{i}_j: 1\le j \le p\}\) from \(\sigma\) to \(\sigma_i\). The resulting network \(\mathcal{G}_E = (\mathcal{V}_E, \mathcal{E}_E)\) has node set
\(
\mathcal{V}_E = \mathcal{V} \cup \{\sigma, \sigma_E\} \cup \{i_e : e \in E\}
\)
and edge set
\(
\mathcal{E}_E = (\mathcal{E}^{m} \setminus E) \cup \{e_{1}, e_{2}, e' : e \in E\} \cup \{d_j : 1 \le j \le c\} \cup \{d^{i}_j : 1 \le j \le p, 1 \le i \le s\}.
\)
Observe that the minimum cut capacity between \(\sigma_E\) and \(\rho\) in \(\mathcal{G}_E\) equals \(|\operatorname{mincut}(E, \rho)|\), which is the minimum cut capacity separating \(E\) from \(\rho\) in \(\mathcal{G}^{m}\).

\begin{lemma}\label{lem:disjoint_paths}
Let \(\tau\) be a nonnegative integer satisfying \(2\tau < C_{\min}\). For any edge set \(E\) such that
\[
    |\operatorname{mincut}(E,\rho)| \leq 2m\tau,
\]
the minimum cut capacity between \(\sigma\) and \(\rho\) in \(\mathcal{G}_E\) is exactly \(sp+|\operatorname{mincut}(E,\rho)|\).
\end{lemma}

\begin{proof}
The minimum cut capacity is at most \(|\operatorname{Out}(\sigma)| = sp+c\), witnessed by the cut \(\mathcal{U} = \{\sigma\}\). To establish the lower bound \(sp+c\), consider an arbitrary cut \(\mathcal{U}\) separating \(\sigma\) from \(\rho\). We distinguish two cases:
\begin{enumerate}
    \item \(\sigma_i \notin \mathcal{U}\) for all \(i \in [s]\);
    \item There exists a nonempty subset \(I\subseteq S\) such that \(I\subseteq \mathcal{U}\) and \((S\setminus I)\cap \mathcal{U} =\emptyset\).
\end{enumerate}

In Case 1), if \(\sigma_E \notin \mathcal{U}\), then \(\operatorname{Out}(\sigma) \subseteq \operatorname{Cut}(\mathcal{U})\), which gives
\(   |\operatorname{Cut}(\mathcal{U})| \ge |\operatorname{Out}(\sigma)| = sp+c\). 
If \(\sigma_E \in \mathcal{U}\), let \(\mathcal{U}' = \mathcal{U} \setminus \{\sigma\}\). Then
\[ \operatorname{Cut}(\mathcal{U})=  \operatorname{Cut}(\mathcal{U}')  \cup \{d^{i}_{j}:  1\le j \le p, 1\leq i \le s\}.
\]
Note that \(\mathcal{U}'\) is a cut separating \(\sigma_E\) from \(\rho\). Hence,
\(|\operatorname{Cut}(\mathcal{U}')| \ge c\), 
which yields \(|\operatorname{Cut}(\mathcal{U})| \ge sp+c\).

In Case 2), all \((s-|I|) p\) edges in \(\bigcup_{\sigma_i \in S\setminus I} \operatorname{In}(\sigma_i)\) are in \(\operatorname{Cut}(\mathcal{U})\). Let \(\mathcal{U}' = \mathcal{U} \setminus \{\sigma\}\). We have
\[
\operatorname{Cut}(\mathcal{U}') \subseteq \operatorname{Cut}(\mathcal{U}) \setminus \bigcup_{\sigma_i \in S\setminus I} \operatorname{In}(\sigma_i).\] 
Since \(\mathcal{U}'\) is a cut separating \(\bigcup_{\sigma_i \in I}\operatorname{Out}(\sigma_i)\) from \(\rho\) in \(\mathcal{G}^{m}\), it follows that \(|\operatorname{Cut}(\mathcal{U}')| \ge m C_{\min}^{I}\). By the definition of \(\frac{p}{m}\), \(m C_{\min}^{I}\geq p |I|+2m\tau\). Therefore,
\begin{align*} 
|\operatorname{Cut}(\mathcal{U})| &\ge p |I|+2m\tau +p (s-|I|) \\
&\ge sp+c. \end{align*} 
This completes the proof.
\end{proof}

Combining Lemma \ref{lem:disjoint_paths} with Menger’s theorem immediately yields the following corollary.

\begin{corollary}\label{cor:disjoint_paths}
Suppose \(2\tau < C_{\min}\). For any edge set \(E\subseteq \mathcal{E}^{m}\) satisfying
\[
|\operatorname{mincut}(E,\rho)| \leq 2m\tau,
\]
there exist \(p\) edge-disjoint paths from \(\sigma_i\) to \(\rho\) for each \(i\in [s]\), together with \(|\operatorname{mincut}(E,\rho)|\) edge-disjoint paths originating from some edge \(e \in E\) to \(\rho\), such that all these paths in \(\mathcal{G}^{m}\) are pairwise edge-disjoint.
\end{corollary}

Next, we provide a sufficient condition for the existence of a linear network code for the model \((\mathcal{N}, T, \tau)\). The proof is based on the algebraic method first introduced in \cite{KM2003}. Define
\begin{equation}\label{eq:delta}
\mathscr{A}(\tau) \triangleq \big\{E\subseteq \mathcal{E}: |E|=|\operatorname{mincut}(E,\rho)|=2\tau \big\},
\end{equation}
where \(\operatorname{mincut}(E,\rho)\) denotes the minimum cut separating \(E\) from \(\rho\) in the network \(\mathcal{N}\).

\begin{theorem}\label{thm:existence-linear-nc}
Let \(\mathcal{N}\) be a network and let \(f(\mathbf{x}) = \mathbf{x} \cdot T\) be the target function, with \(T\) invertible. If \(2\tau < C_{\min}\) and
\[
\min_{\substack{C \in \Lambda(\mathcal{N}):\\ |C|>2\tau}} \frac{|C| - 2\tau}{|I_{C}|} =\frac{p}{m},
\]
where \(p\) and \(m\) are positive integers, then there exists a \((p,m)\) linear network code over \(\mathbb{F}_q\) feasible for \((\mathcal{N}, T, \tau)\), provided \(q\) is sufficiently large.
\end{theorem}

\begin{proof}
Consider a randomized linear network code where the local encoding coefficients are chosen independently and uniformly from \(\mathbb{F}_q\). The entries of the global encoding matrices \(F\) and \(G\) are then rational functions of these random variables. 

To ensure robustness against \(\tau\) errors, it suffices that for every \(E \in \mathscr{A}(\tau)\), the matrix \(\binom{F}{ G_E}\) has full row rank \(sp + 2m\tau\), where \(G_E\) denotes the submatrix of \(G\) consisting of the rows indexed by the edges in \(E\). Fix an arbitrary \(E \in \mathscr{A}(\tau)\), and let \(E^m \subseteq \mathcal{E}^m\) be the set of \( 2m\tau\) edges obtained by expanding \(E\) in \(\mathcal{G}^m\). By Corollary \ref{cor:disjoint_paths}, since \(|\operatorname{mincut}(E^{m},\rho)|=2m\tau\), there exist \(p\) paths from each \(\sigma_i\) to \(\rho\), and \(2m\tau\) paths from edges in \(E^{m}\) to \(\rho\), all residing in \(\mathcal{G}^{m}\) and pairwise edge-disjoint. Assign the \(p\) paths from \(\sigma_i\) to \(\rho\) to carry the \(p\) source messages generated at $\sigma_i$; intermediate nodes on the paths originating from \(E^{m}\) simply forward incoming packets. By identifying the message on each edge of \(\mathcal{N}\) with the messages on its \(m\) parallel copies in \(\mathcal{G}^{m}\), this scheme induces a \((p,m)\) linear network code on \(\mathcal{N}\). This yields a specific realization where there exist \(sp + 2m\tau\) columns in \(\binom{F}{ G_E}\) forming an invertible submatrix. Thus, the determinant of this square submatrix, denoted by \(B(E)\), is a nonzero polynomial in the local encoding coefficients. 

By the Schwartz–Zippel lemma, since \(q\) is sufficiently large, there exists an assignment of coefficients such that \(\prod_{E \in \mathscr{A}(\tau)} B(E) \neq 0\). For this assignment, \(\binom{F}{ G_E}\) has full row rank for all \(E \in \mathscr{A}(\tau)\), which guarantees that \(\mathbf{x}F + \mathbf{z}G \neq \mathbf{x}'F + \mathbf{z}'G\) for all distinct \(\mathbf{x},\mathbf{x}'\) and error vectors with \(\operatorname{wt}_H(\mathbf{z}),\operatorname{wt}_H(\mathbf{z}') \le \tau\). Since \(T\) is invertible, the full row rank of \(F\) further allows the sink to recover \(\mathbf{x}\) and compute \(f(\mathbf{x}) = \mathbf{x} \cdot T\). Thus, the code is feasible for \((\mathcal{N}, T, \tau)\).
\end{proof}

\begin{corollary}\label{cor:tightness_s2}
Let \(\mathcal{N}\) be a network and let \(f(\mathbf{x}) = \mathbf{x} \cdot T\) be the target function, with \(T\) invertible. If \(2\tau < C_{\min}\), then
\[
C(\mathcal{N},T,\tau) =\min_{\substack{C \in \Lambda(\mathcal{N}):\\ |C|>2\tau}} \frac{|C| - 2\tau}{|I_{C}|}.
\]
\end{corollary}

\begin{proof}
This follows immediately from Theorem \ref{thm:robust_bound2} and Theorem \ref{thm:existence-linear-nc}.
\end{proof}

\begin{remark}
If the network \(\mathcal{N}\) satisfies \(C_{\min} = C_{\min}^{S}\), then for \(l=1\) or \(l=s\), the bounds in Theorems \ref{thm:robust_bound1} and \ref{thm:robust_bound2} are tight, i.e., the robust computing capacity \(C(\mathcal{N}, T, \tau)\) is fully characterized. However, in general, for \(2 \leq l \leq s-1\) or \(C_{\min} \leq 2\tau < C_{\min}^{S}\), whether these upper bounds are tight remains an open problem.
\end{remark}

\subsection{An Example}

In this subsection, we present an example with a specific network and a vector-linear target function. It illustrates that the bounds in Theorems \ref{thm: upper bound 2 of vector linear} and \ref{thm:robust_bound2} are strictly tighter than those in Theorems \ref{thm: upper bound 1 of vector linear} and \ref{thm:robust_bound1}, respectively. Moreover, the bound in Theorem \ref{thm: upper bound 2 of vector linear} is shown to be tight in this setting.

\begin{figure}
       \centering
    \begin{tikzpicture}[roundnode/.style={circle,draw=black,thick,minimum size=1mm}
    ]
    \node[roundnode,label=above:\(\sigma_{1}\)] (r11) at (-2,1) {};
    \node[roundnode,label=above:\(\sigma_{2}\)] (r12) at (0,1) {};
    \node[roundnode,label=above:\(\sigma_{3}\)] (r13) at (2,1) {};
    \node[roundnode] (r21) at (-1,0) {};
    \node[roundnode] (r22) at (1,0) {};
    \node[roundnode,label=below:\(\rho\)] (r31) at (0,-1) {};
    \draw[->] (r11) -- node[below] {\(e_{1}\)} (r21);
    \draw[->] (r12) -- node[above] {\(e_{2}\)} (r21);
    \draw[->] (r12) -- node[above] {\(e_{3}\)} (r22);
    \draw[->] (r13) -- node[below] {\(e_{4}\)} (r22);
    \draw[->] (r21) -- node[below] {\(e_{5}\)} (r31);
    \draw[->] (r22) -- node[below] {\(e_{6}\)} (r31);
    \end{tikzpicture}
          \captionsetup{font=scriptsize}
          \caption{Network \(\mathcal{N}\) with three source nodes, where each \(e_{i}\) is a bundle of \(6\) parallel edges.}
    \label{fig: example 1}
   \end{figure}
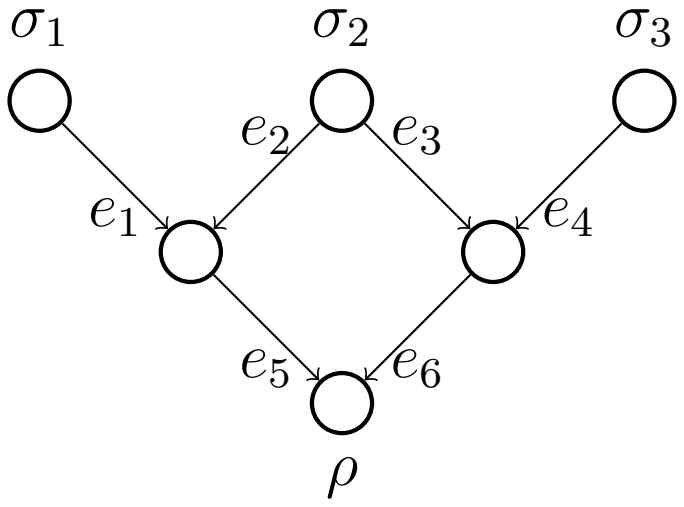

\begin{example}\label{ex:example_1}
Consider the network \(\mathcal{N}\) with three source nodes depicted in Fig.~\ref{fig: example 1}. The source messages are generated over the finite field \(\mathbb{F}_2\). In the network \(\mathcal{N}\), each \(e_i\) (\(1 \le i \le 6\)) in Fig.~\ref{fig: example 1} represents a bundle of \(6\) parallel unit-capacity edges. Consider the vector-linear target function \(f(\mathbf{x}) = \mathbf{x}\cdot T\), where
\begin{align}
    \mathbf{x} = (x_{1},x_{2},x_{3}), \qquad  T=\left(\begin{array}{cc}
         1& 0 \\
         0& 1 \\
         1& 0 
    \end{array}\right).
\end{align}

We now compute the upper bound given by Theorem \ref{thm: upper bound 1 of vector linear}.
\begin{itemize}
    \item For cut sets \(C\) with \(\operatorname{Rank}(T_{I_{C}})=1\), we have \(I_{C}=\{\sigma_{i}\}\) for some \(i \in \{1,2,3\}\), or \(I_{C}=\{\sigma_{1},\sigma_{3}\}\). In this case, the minimum size of such cut sets is \(6\), which gives \(C(\mathcal{N},T)\leq 6\).
    \item For cut sets \(C\) with \(\operatorname{Rank}(T_{I_{C}})=2\), the set \(I_{C}\) may be \(\{\sigma_{1},\sigma_{2}\}\), \(\{\sigma_{2},\sigma_{3}\}\), or \(\{\sigma_{1},\sigma_{2},\sigma_{3}\}\). In this case, the minimum size of such cut sets is \(12\), which again gives \(C(\mathcal{N},T)\leq 6\).
\end{itemize}
Therefore, the bound in Theorem~\ref{thm: upper bound 1 of vector linear} is \(6\).

Next, we compute the bound given by Theorem~\ref{thm: upper bound 2 of vector linear}.
\begin{itemize}
    \item For cut sets \(C\) with \(|I_{C}|=1\), i.e., \(I_{C}=\{\sigma_{i}\}\) for some \(i\in\{1,2,3\}\), there exists no nontrivial strong partition of \(C\). Thus, we obtain \(C(\mathcal{N},T) \leq 6\). 
    \item For cut sets \(C\) with \(|I_{C}|=2\):
        \begin{itemize}
            \item When \(I_{C}\) is \(\{\sigma_{1},\sigma_{2}\}\) or \(\{\sigma_{2},\sigma_{3}\}\), the strong partition does not improve the bound, and we again obtain \(C(\mathcal{N},T)\leq 6\).
            \item When \(I_{C}=\{\sigma_{1},\sigma_{3}\}\), after the strong partition we have \(I_{C_{1}}=\{\sigma_{1}\}\) and \(I_{C_{2}}=\{\sigma_{3}\}\). The denominator of the bound then becomes \(2\). Since the minimum size of such cut sets is \(12\), it follows that \(C(\mathcal{N},T)\leq 6\).
        \end{itemize}
    \item For cut sets \(C\) with \(|I_{C}|=3\), i.e., \(I_{C}=\{\sigma_{1},\sigma_{2},\sigma_{3}\}\), choosing \(C=e_{5}\cup e_{6}\) and the strong partition \(\mathcal{P}_{C}=\{e_{5},e_{6}\}\) yields \(C(\mathcal{N},T)\leq 4\).
\end{itemize}
Consequently, the bound in Theorem \ref{thm: upper bound 2 of vector linear} is \(4\), which is strictly smaller than the bound in Theorem \ref{thm: upper bound 1 of vector linear}. As shown in Example~\ref{ex:example_2}, there exists a feasible \((4,1)\) network code for the model \((\mathcal{N}, T)\), and hence \(C(\mathcal{N},T) = 4\). Thus, the bound in Theorem \ref{thm: upper bound 2 of vector linear} is tight in this setting.

Furthermore, suppose the sink node is required to compute \(f(\mathbf{x}) = \mathbf{x} \cdot T\) with zero error when at most one edge in the network \(\mathcal{N}\) is corrupted, i.e., \(\tau = 1\). Using the same classification as above, we compute the bounds in Theorems~\ref{thm:robust_bound1} and \ref{thm:robust_bound2}, and obtain
\[
C(\mathcal{N}, T, 1) \le 4,
\qquad
C(\mathcal{N}, T, 1) \le \frac{10}{3},
\]
respectively.
\end{example}

As is known, for the arithmetic sum function, which belongs to a class of nonlinear functions, the strong partition technique strictly improves the upper bound on the computing capacity, as shown in \cite{GYYL2019}. Example~\ref{ex:example_1} demonstrates that for computing linear functions, the bound derived using the strong partition technique also provides a strict improvement. In fact, when the strong partition of the cut set \(C\) is chosen to be the trivial partition \(\mathcal{P}_C = \{C\}\), the bounds in Theorems~\ref{thm: upper bound 2 of vector linear} and \ref{thm:robust_bound2} reduce to those in Theorems~\ref{thm: upper bound 1 of vector linear} and \ref{thm:robust_bound1}, respectively.

\section{Bounds for Function-Computing Linear Network Codes}
\label{sec:4}

In this section, we investigate properties of linear error-correcting network codes for function computation. We introduce the minimum distance of a linear network code, which quantifies its capability to tolerate link errors. We establish a Singleton-like bound on this minimum distance for general target functions over \(\mathbb{F}_q\). For vector-linear target functions, we further derive an improved Singleton-like bound that outperforms the bound in \cite{WXG2023}. An example is given to illustrate the strict improvement of our bound over the prior result. Finally, we present the Hamming-like bound for function-computing linear network codes. For simplicity, we restrict our attention to scalar linear network codes throughout this section, in which case the computing rate satisfies \(w=k\).

\subsection{Minimum Distance of Linear Network Codes}

We generalize the distance metric introduced in \cite{WXG2023} from vector-linear functions to arbitrary target functions over \(\mathbb{F}_{q}\). We assume without loss of generality that the target function \(f\) depends non-trivially on every source variable. Specifically, for any non-empty subset \(I \subseteq S\), there exists a vector \(\mathbf{a}_{S\setminus I} \in \mathbb{F}_q^{|S\setminus I|}\) such that \(f(x_I, \mathbf{a}_{S\setminus I})\) is non-constant with respect to \(x_I\). For any \(\mathbf{y}_1, \mathbf{y}_2 \in \mathbb{F}_q^{|\operatorname{In}(\rho)|}\), we define the distance metric
\begin{equation}
d(\mathbf{y}_1, \mathbf{y}_2) \triangleq \min\big\{\operatorname{wt}_H(\mathbf{z}) : \mathbf{z} G = \mathbf{y}_1 - \mathbf{y}_2\big\}.
\end{equation}

\begin{definition}\label{def:min_distance}
For a \((w,1)\) linear network code \(\mathcal{C}\) feasible for \((\mathcal{N}, f)\), its minimum distance is defined as
\begin{align*}
d_{\min}\left(\mathcal{C}, f, w\right)
\triangleq \min_{\substack{\mathbf{x}, \mathbf{x}' \in \mathbb{F}_q^{ws}:\\ f(\mathbf{x}) \neq f(\mathbf{x}')}} d(\mathbf{x} F, \mathbf{x}' F).
\end{align*}
\end{definition}

The following theorem shows that this minimum distance characterizes the error robustness of \(\mathcal{C}\) for computing the target function over \(\mathbb{F}_q\).

\begin{theorem}\label{thm:min_dist_error}
Let \(\tau\) be a positive integer. A \((w,1)\) linear network code \(\mathcal{C}\) feasible for \((\mathcal{N}, f)\) is robust against \(\tau\) link errors if and only if \(d_{\min}(\mathcal{C}, f, w) \ge 2\tau + 1\).
\end{theorem}

\begin{proof}
First, suppose that \(d_{\min}(\mathcal{C}, f, w) \ge 2\tau + 1\). Assume for contradiction that there exist source messages \(\mathbf{x}, \mathbf{x}' \in \mathbb{F}_q^{ws}\) with \(f(\mathbf{x}) \neq f(\mathbf{x}')\) and error vectors \(\mathbf{z}, \mathbf{z}' \in \mathbb{F}_q^{|\mathcal{E}|}\) satisfying \(\operatorname{wt}_H(\mathbf{z}), \operatorname{wt}_H(\mathbf{z}') \le \tau\) such that
\[
\mathbf{x}F + \mathbf{z}G = \mathbf{x}'F + \mathbf{z}'G.
\]
Rearranging, we obtain \(\mathbf{x}F - \mathbf{x}'F = (\mathbf{z}' - \mathbf{z})G\). Since \(\operatorname{wt}_H(\mathbf{z}' - \mathbf{z}) \le 2\tau\), it follows that \(d(\mathbf{x}F, \mathbf{x}'F) \le 2\tau\). This contradicts the assumption \(d_{\min}(\mathcal{C}, f, w) \ge 2\tau + 1\). Therefore, \(\mathcal{C}\) is robust against \(\tau\) link errors.

Conversely, assume that \(\mathcal{C}\) is robust against \(\tau\) link errors. We show that \(d_{\min}(\mathcal{C}, f, w) \ge 2\tau + 1\). Suppose to the contrary that there exist \(\mathbf{x}_1, \mathbf{x}_2 \in \mathbb{F}_q^{ws}\) with \(f(\mathbf{x}_1) \neq f(\mathbf{x}_2)\) such that \(d(\mathbf{x}_1F, \mathbf{x}_2F) \le 2\tau\). By the definition of \(d(\cdot,\cdot)\), there exists an error vector \(\mathbf{z}\) with \(\operatorname{wt}_H(\mathbf{z}) \le 2\tau\) satisfying \(\mathbf{x}_1F - \mathbf{x}_2F = \mathbf{z}G\). We decompose \(\mathbf{z} = \mathbf{z}_1 - \mathbf{z}_2\), where \(\operatorname{wt}_H(\mathbf{z}_1), \operatorname{wt}_H(\mathbf{z}_2) \le \tau\). Substitution gives
\[
\mathbf{x}_1F + \mathbf{z}_2G = \mathbf{x}_2F + \mathbf{z}_1G,
\]
which contradicts the \(\tau\)-error robustness of \(\mathcal{C}\).
\end{proof}

Define
\[
\Phi(f) \triangleq \big\{\mathbf{x} F - \mathbf{x}' F \,\big|\, \mathbf{x}, \mathbf{x}' \in \mathbb{F}_q^{ws}, f(\mathbf{x}) \neq f(\mathbf{x}')\big\}
\]
and
\[
\Delta(E) \triangleq \big\{\mathbf{z} G \,\big|\, \mathbf{z} \in \mathbb{F}_q^{|\mathcal{E}|},\; \operatorname{supp}(\mathbf{z}) \subseteq E\big\}.
\]
The minimum distance can be equivalently expressed as follows.
\begin{lemma}\label{lem:equivalence_definition}
The minimum distance satisfies
\[
d_{\min}\left(\mathcal{C}, f, w\right) = \min\big\{ |E| \,\big|\, \Phi(f) \cap \Delta(E) \neq \varnothing \big\}.
\]
\end{lemma}

\subsection{Singleton-Like Bound}
\label{subsec:singleton_type_bound}

In this subsection, based on the strong partition of cut sets, we present a Singleton-like bound for linear network codes with respect to target functions over \(\mathbb{F}_{q}\), and further derive a bound for vector-linear target functions. Finally, we provide an example to demonstrate the superiority of the proposed bound over the existing bound in \cite{WXG2023}.

Let \(f\) be a target function over \(\mathbb{F}_q\), and consider a linear network code \(\mathcal{C}=\{g_{e}:e\in \mathcal{E}\}\) with computing rate \(w\) that is feasible for the model \((\mathcal{N}, f)\). For any cut set \(C \in \Lambda(\mathcal{N})\), it follows from the definition of the minimum distance that \(d_{\min}(\mathcal{C}, f, w) \le |C|\). Let \(C_{\mathcal{C}}\) be the edge set obtained by removing the last \(d_{\min}(\mathcal{C}, f, w)-1\) edges of \(C\) in the topological order. For any strong partition \(\mathcal{P}_{C}=\{C_1,C_2,\cdots,C_m\}\) of \(C\), let \(I\triangleq I_C\), \(J\triangleq J_C\), \(I_i\triangleq I_{C_{i}}\) for \(i \in [m]\), and \(L = I\setminus (\bigcup_{i=1}^{m}I_i)\). We state the following lemma.

\begin{lemma}\label{lem:nonequality of equivalent}
For any given \(\mathbf{a}_{L} \in \mathbb{F}_{q}^{w|L|}\) and \(\mathbf{a}_{J} \in\mathbb{F}_{q}^{w|J|}\), if two vectors \(\mathbf{b}_{I_{i}}\) and \(\mathbf{b}_{I_{i}}^{\prime}\) in \(\mathbb{F}_{q}^{w|I_{i}|}\) are not \((I_{i},\mathbf{a}_{L}, \mathbf{a}_{J})\)-equivalent for some \(1 \le i \le m\), then \(C_{\mathcal{C}}\cap C_i\neq \varnothing\), and
\begin{align*}
 g_{C_{\mathcal{C}}\cap C_i}(\mathbf{b}_{I_{i}}, \mathbf{a}_{L}, \mathbf{a}_{J}) \neq g_{C_{\mathcal{C}}\cap C_i}(\mathbf{b}_{I_{i}}^{\prime}, \mathbf{a}_{L}, \mathbf{a}_{J}).
\end{align*}
\end{lemma}

\begin{proof}
Since \(\mathbf{b}_{I_{i}}\) and \(\mathbf{b}'_{I_{i}}\) are not \((I_i, \mathbf{a}_L, \mathbf{a}_J)\)-equivalent, there exist vectors \(\{\mathbf{c}_{I_j}\}_{j \neq i}\) and \(\mathbf{d} \in \mathbb{F}_{q}^{w|S \setminus (I \cup J)|}\) such that
\[
    f(\mathbf{b}_{I_{i}}, \{\mathbf{c}_{I_j}\}_{j \neq i}, \mathbf{a}_L, \mathbf{a}_J, \mathbf{d} )\neq 
    f(\mathbf{b}'_{I_{i}}, \{\mathbf{c}_{I_j}\}_{j \neq i}, \mathbf{a}_L, \mathbf{a}_J, \mathbf{d} ).
\]
Let \(\mathbf{x}=(\mathbf{b}_{I_{i}}, \{\mathbf{c}_{I_j}\}_{j \neq i}, \mathbf{a}_L, \mathbf{a}_J, \mathbf{d})\) and \(\mathbf{x}'=(\mathbf{b}_{I_{i}}', \{\mathbf{c}_{I_j}\}_{j \neq i}, \mathbf{a}_L, \mathbf{a}_J, \mathbf{d})\). Suppose the source messages \(\mathbf{x}\) and \(\mathbf{x}'\) have the same error-free output on \(C_{\mathcal{C}}\), i.e., \(g_{C_{\mathcal{C}}}(\mathbf{x})=g_{C_{\mathcal{C}}}(\mathbf{x}')\). Since \(|C\setminus C_{\mathcal{C}}|=d_{\min}(\mathcal{C}, f, w)-1\), there exists an error vector \(\mathbf{z}\in \mathbb{F}_{q}^{|\mathcal{E}|}\) with \(\operatorname{supp}(\mathbf{z})\subseteq C\setminus C_{\mathcal{C}}\) such that
\[
\tilde{g}_{C}(\mathbf{x},\mathbf{z})=\tilde{g}_{C}(\mathbf{x}',\mathbf{0}).
\]
Let \(\bar{C} = \left(\bigcup_{\sigma \in S \setminus I} \operatorname{Out}(\sigma)\right) \setminus C\). Then,
\[
 \tilde{g}_{C\cup \bar{C}}(\mathbf{x},\mathbf{z})=\tilde{g}_{C\cup \bar{C}}(\mathbf{x}',\mathbf{0}).
\]
Since \(C\cup \bar{C}\) is a global cut, the sink node \(\rho\) receives the same information, i.e.,
\[
\mathbf{x} F+ \mathbf{z} G =\mathbf{x}' F,
\]
where \(F\) and \(G\) are the global encoding matrix and the error propagation matrix of \(\mathcal{C}\), respectively. This contradicts the definition of the minimum distance. Hence, the source messages \(\mathbf{x}\) and \(\mathbf{x}'\) have different error-free outputs on \(C_{\mathcal{C}}\). By the definition of the strong partition, the information transmitted on \(C_{i}\) depends only on the source messages in \(I_{i}\), \(L\), and \(J\). Therefore, \(\mathbf{x}\) and \(\mathbf{x}'\) have the same error-free output on \(C\setminus C_{i}\). Hence, \(C_{\mathcal{C}}\cap C_i \neq \emptyset\), and \(g_{C_{\mathcal{C}}\cap C_i }(\mathbf{x})\neq g_{C_{\mathcal{C}}\cap C_i }(\mathbf{x}')\). This implies
\[
    g_{C_{\mathcal{C}}\cap C_i}(\mathbf{b}_{I_{i}}, \mathbf{a}_{L}, \mathbf{a}_{J}) \neq g_{C_{\mathcal{C}}\cap C_i}(\mathbf{b}_{I_{i}}^{\prime}, \mathbf{a}_{L}, \mathbf{a}_{J}).
\]
\end{proof}

Setting the strong partition of \(C\) to be the trivial partition \(\mathcal{P}_{C}=\{C\}\) yields the following result.
\begin{corollary}\label{cor:noneqality of equivalence}
For any given \(\mathbf{a}_{J} \in\mathbb{F}_{q}^{w|J|}\), if two vectors \(\mathbf{b}_{I}\) and \(\mathbf{b}_{I}^{\prime}\) in \(\mathbb{F}_{q}^{w|I|}\) are not \((I, J, \mathbf{a}_{J})\)-equivalent, then
\begin{align*}
 g_{C_{\mathcal{C}}}(\mathbf{b}_{I}, \mathbf{a}_{J}) \neq g_{C_{\mathcal{C}}}(\mathbf{b}_{I}^{\prime}, \mathbf{a}_{J}).
\end{align*}
\end{corollary}

By exploiting the properties of the equivalence classes established above, we can now derive the Singleton-like bound for linear network codes with respect to general target functions.

\begin{theorem}\label{thm:general_singleton_bound}
Let \(\mathcal{N}\) be a network and \(f\) a target function over \(\mathbb{F}_{q}\). If there exists a linear network code \(\mathcal{C}\) that is feasible for the model \((\mathcal{N},f)\) and has rate \(w\), then
\[
d_{\min}(\mathcal{C}, f, w) \leq \min_{C \in \Lambda(\mathcal{N})} \big( |C| - w \cdot \log_{q} n_{C,f} \big) + 1.
\]
\end{theorem}

\begin{proof}
For any given \(\mathbf{a}_{L} \in \mathbb{F}_{q}^{w|L|}\), \(\mathbf{a}_{J} \in\mathbb{F}_{q}^{w|J|}\), and an \((I,J,\mathbf{a}_{J})\)-equivalence class \(cl[\mathbf{a}_{J}]\), by Lemma \ref{lem:nonequality of equivalent}, for any two vectors \(\mathbf{x}\) and \(\mathbf{x}'\) induced by two distinct elements of the set \(\mathbb{N}( \mathbf{a}_{L}, cl[\mathbf{a}_{J}])\), we have
\[
    g_{C_{\mathcal{C}}}(\mathbf{x},\mathbf{a}_{L},\mathbf{a}_{J}) \neq  g_{C_{\mathcal{C}}}(\mathbf{x}',\mathbf{a}_{L},\mathbf{a}_{J}).
\]
Furthermore, according to Corollary \ref{cor:noneqality of equivalence}, for any two vectors \(\mathbf{u}\) and \(\mathbf{v}\) from two distinct \((I,J,\mathbf{a}_{J})\)-equivalence classes, we have
\[
      g_{C_{\mathcal{C}}}(\mathbf{u}, \mathbf{a}_{J}) \neq  g_{C_{\mathcal{C}}}(\mathbf{v},\mathbf{a}_{J}).
\]
Consequently, we obtain
\[
    \sum_{\text{all } cl[\mathbf{a}_{J}]} N(cl[\mathbf{a}_{J}])\leq q^{|C_{\mathcal{C}}|}.
\]
By the definition of \(n_{C,f}\), and the fact that \(|C_{\mathcal{C}}|=|C|-d_{\min}(\mathcal{C}, f, w)+1\), we have
\[
    n_{C,f}^{w}\leq q^{|C|-d_{\min}(\mathcal{C}, f, w)+1},
\]
which gives
\[
    d_{\min}(\mathcal{C}, f, w) \leq |C|-w\cdot \log_{q} n_{C,f} +1.
\]
Since the cut set \(C\) is arbitrary, the proof is completed.
\end{proof}

For vector-linear target functions, we can explicitly quantify the term \(n_{C,f}\) in Theorem \ref{thm:general_singleton_bound} using the rank-based algebraic characterization in Lemma \ref{lem:n_C_f}. This yields the following improved Singleton-like bound.

\begin{corollary}\label{cor:singleton-like bound of vector-linear}
Given a network \(\mathcal{N}\) and a vector-linear target function \(f(\mathbf{x})=\mathbf{x} \cdot T\). If there exists a linear network code \(\mathcal{C}\) that is feasible for the model \((\mathcal{N},f)\) and has rate \(w\), then
\[
d_{\min}(\mathcal{C}, f, w) \leq \min_{C \in \Lambda(\mathcal{N})}\left\{|C|-w \cdot \max_{\mathcal{P}_C} R_T(\mathcal{P}_C) \right\}+1,
\]
where \(R_T(\mathcal{P}_C)\) is defined as in Lemma \ref{lem:n_C_f}.
\end{corollary}

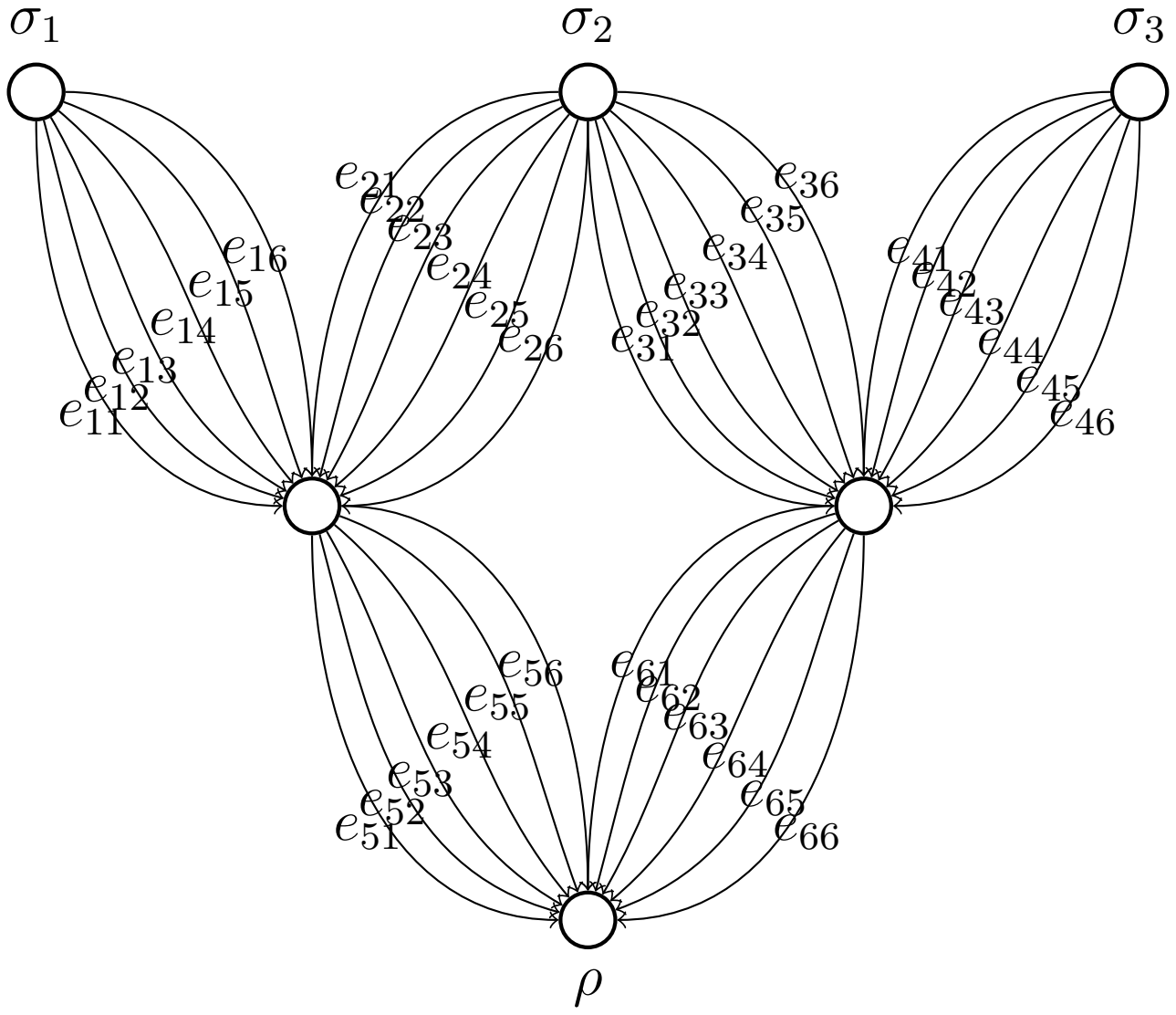
\begin{remark}
Consider a vector-linear target function \(f(\mathbf{x})=\mathbf{x}\cdot T\). For any cut set \(C\in \Lambda(\mathcal{N})\), choosing its trivial strong partition \(\mathcal{P}_{C}=\{C\}\) in Corollary \ref{cor:singleton-like bound of vector-linear} yields
\[
    d_{\min}(\mathcal{C}, f, w) \leq \min_{C \in \Lambda(\mathcal{N})}\left\{|C|-w \cdot \operatorname{Rank}(T_{I_{C}}) \right\}+1.
\]
This matches the Singleton-like bound proposed in \cite{WXG2023}. Therefore, Corollary \ref{cor:singleton-like bound of vector-linear} improves upon the result in \cite{WXG2023}.
\end{remark}

We now present an example to demonstrate that Corollary \ref{cor:singleton-like bound of vector-linear} strictly improves upon the bound in \cite{WXG2023}.

\begin{figure}
       \centering
    \begin{tikzpicture}[roundnode/.style={circle,draw=black,thick,minimum size=1mm}
    ]
    \node[roundnode,label=above:$\sigma_{1}$] (r11) at (-4,3) {};
    \node[roundnode,label=above:$\sigma_{2}$] (r12) at (0,3) {};
    \node[roundnode,label=above:$\sigma_{3}$] (r13) at (4,3) {};
    \node[roundnode] (r21) at (-2,0) {};
    \node[roundnode] (r22) at (2,0) {};
    \node[roundnode,label=below:$\rho$] (r31) at (0,-3) {};

    \draw[->] (r11) to[out=-90,in=180] node[midway, below] {$e_{11}$} (r21);
   \draw[->] (r11) to[out=-75,in=165] node[midway, below] {$e_{12}$} (r21);
   \draw[->] (r11) to[out=-60,in=150] node[midway, below] {$e_{13}$} (r21);
   \draw[->] (r11) to[out=-40,in=130] node[midway, below] {$e_{14}$} (r21);
   \draw[->] (r11) to[out=-20,in=110] node[midway, below] {$e_{15}$} (r21);
   \draw[->] (r11) to[out=0,in=90] node[midway, below] {$e_{16}$} (r21);
    \draw[->] (r12) to[out=-180,in=90] node[midway, above] {$e_{21}$} (r21);
    \draw[->] (r12) to[out=-165,in=75] node[midway, above] {$e_{22}$} (r21);
    \draw[->] (r12) to[out=-150,in=60] node[midway, above] {$e_{23}$} (r21);
    \draw[->] (r12) to[out=-130,in=40] node[midway, above] {$e_{24}$} (r21);
    \draw[->] (r12) to[out=-110,in=20] node[midway, above] {$e_{25}$} (r21);
    \draw[->] (r12) to[out=-90,in=0] node[midway, above] {$e_{26}$} (r21);
  \draw[->] (r12) to[out=-90,in=180] node[midway, above] {$e_{31}$} (r22);
  \draw[->] (r12) to[out=-75,in=165] node[midway, above] {$e_{32}$} (r22);
  \draw[->] (r12) to[out=-60,in=150] node[midway, above] {$e_{33}$} (r22); 
  \draw[->] (r12) to[out=-40,in=130] node[midway, above] {$e_{34}$} (r22);
  \draw[->] (r12) to[out=-20,in=110] node[midway, above] {$e_{35}$} (r22);
  \draw[->] (r12) to[out=0,in=90] node[midway, above] {$e_{36}$} (r22); 
    \draw[->] (r13) to[out=-180,in=90] node[midway, below] {$e_{41}$} (r22);
    \draw[->] (r13) to[out=-165,in=75] node[midway, below] {$e_{42}$} (r22);
    \draw[->] (r13) to[out=-150,in=60] node[midway, below] {$e_{43}$} (r22);
    \draw[->] (r13) to[out=-130,in=40] node[midway, below] {$e_{44}$} (r22);
    \draw[->] (r13) to[out=-110,in=20] node[midway, below] {$e_{45}$} (r22);
    \draw[->] (r13) to[out=-90,in=0] node[midway, below] {$e_{46}$} (r22);
  \draw[->] (r21) to[out=-90,in=180] node[midway, below] {$e_{51}$} (r31);
  \draw[->] (r21) to[out=-75,in=165] node[midway, below] {$e_{52}$} (r31);
  \draw[->] (r21) to[out=-60,in=150] node[midway, below] {$e_{53}$} (r31);
  \draw[->] (r21) to[out=-40,in=130] node[midway, below] {$e_{54}$} (r31);
  \draw[->] (r21) to[out=-20,in=110] node[midway, below] {$e_{55}$} (r31);
  \draw[->] (r21) to[out=0,in=90] node[midway, below] {$e_{56}$} (r31);
    \draw[->] (r22) to[out=-180,in=90] node[midway, below] {$e_{61}$} (r31);
    \draw[->] (r22) to[out=-165,in=75] node[midway, below] {$e_{62}$} (r31);
    \draw[->] (r22) to[out=-150,in=60] node[midway, below] {$e_{63}$} (r31);
    \draw[->] (r22) to[out=-130,in=40] node[midway, below] {$e_{64}$} (r31);
    \draw[->] (r22) to[out=-110,in=20] node[midway, below] {$e_{65}$} (r31);
    \draw[->] (r22) to[out=-90,in=0] node[midway, below] {$e_{66}$} (r31);
    \end{tikzpicture}
\begin{tabular}{ccc}
\hline
$g_{e_{11}}:x_{11}$ & $g_{e_{21}}:x_{21}$ & $g_{e_{43}}:x_{31}$  \\
$g_{e_{12}}:x_{12}$ & $g_{e_{22}}:x_{22}$ &$g_{e_{44}}:x_{32}$ \\
$g_{e_{13}}:x_{13}$ & $g_{e_{35}}:x_{23}$ & $g_{e_{45}}:x_{33}$ \\
$g_{e_{14}}:x_{14}$ & $g_{e_{36}}:x_{24}$ & $g_{e_{46}}:x_{34}$ \\
\cline{1-3}
$g_{e_{51}}:x_{11}$ & $g_{e_{55}}:x_{21}$ & $g_{e_{63}}:x_{31}$ \\
$g_{e_{52}}:x_{12}$ & $g_{e_{56}}:x_{22}$ & $g_{e_{64}}:x_{32}$ \\
$g_{e_{53}}:x_{13}$ & $g_{e_{61}}:x_{23}$ & $g_{e_{65}}:x_{33}$ \\
$g_{e_{54}}:x_{14}$ & $g_{e_{62}}:x_{24}$ & $g_{e_{66}}:x_{34}$ \\
\hline
\end{tabular}
          \captionsetup{font=scriptsize}
          \caption{A coding scheme to compute \(f(x_{1},x_{2},x_{3})=(x_{1}+x_{3},x_{2})\) over \(\mathbb{F}_{2}\) with the computing rate \(4\), where \(\mathbf{x}_{i} = (x_{i1}, x_{i2},x_{i3},x_{i4})\) is the source message vector generated by \(\sigma_{i}\) for \(i=1,2,3\).}
          \label{fig: example 2}
 \end{figure}

\begin{example}\label{ex:example_2}
We continue to focus on the network function computation problem described in Example \ref{ex:example_1}. Let \(e_{i}=\{e_{i1},e_{i2},\cdots,e_{i6}\}\) for \(1\leq i \leq 6\). We construct a scalar linear network code \(\mathcal{C}\) with a computing rate of \(4\), as described in Fig.~\ref{fig: example 2}. 

We first calculate the upper bound on the minimum distance of \(\mathcal{C}\) using \cite[Theorem IV.2]{WXG2023}.
\begin{itemize}
    \item If the cut set \(C\) satisfies \(\operatorname{Rank}(T_{I_{C}})=1\), then all possible scenarios for \(I_{C}\) are \(\{\sigma_{i}\}\) for \(i\in [3]\) and \(\{\sigma_{1},\sigma_{3}\}\). In this case, the minimum size of such cut sets is \(6\), so \(d_{\min}(\mathcal{C},f,w) \leq 3\).
    \item If the cut set \(C\) satisfies \(\operatorname{Rank}(T_{I_{C}})=2\), it is necessary that \(|I_{C}| \geq 2\). The size of such cut sets is at least \(12\), yielding \(d_{\min}(\mathcal{C},f,w) \leq 5\).
\end{itemize}
In conclusion, \cite[Theorem IV.2]{WXG2023} gives that \(d_{\min}(\mathcal{C},f,w) \leq 3\).

Next, we compute the upper bound on the minimum distance using Corollary \ref{cor:singleton-like bound of vector-linear}.
\begin{itemize}
    \item If the cut set \(C\) satisfies \(|I_C| = 1\), then \(C\) only has the trivial strong partition. Thus, \(d_{\min}(\mathcal{C},f,w) \leq 3\).
    \item If the cut set \(C\) satisfies \(|I_C| > 1\), it can be verified that choosing \(C = e_{5} \cup e_{6}\) and the strong partition \(\mathcal{P}_{C}=\{e_{5},e_{6}\}\) yields the minimum upper bound \(1\).
\end{itemize}
Therefore, Corollary \ref{cor:singleton-like bound of vector-linear} gives \(d_{\min}(\mathcal{C},f,w) \leq 1\), which provides a better upper bound compared to \cite[Theorem IV.2]{WXG2023}.

On the other hand, we observe that \( F=I_{12} \) and \( G=\begin{bmatrix}
        G_{1}\\
        I_{12} \end{bmatrix} \)
where
\begin{equation*}
\scalebox{0.75}{$
     G_{1}=\left( \begin{array}{cccc}
        I_{4} & \mathbf{0}_{4\times 2} &\mathbf{0}_{4\times 2} & \mathbf{0}_{4\times 4}\\
         \mathbf{0}_{2\times 4} & \mathbf{0}_{2\times 2} & \mathbf{0}_{2\times 2} & \mathbf{0}_{2\times 4} \\
         \mathbf{0}_{2\times 4} & I_{2} & \mathbf{0}_{2\times 2} & \mathbf{0}_{2\times 4} \\
         \mathbf{0}_{8\times 4} & \mathbf{0}_{8\times 2} & \mathbf{0}_{8\times 2} & \mathbf{0}_{8\times 4} \\
         \mathbf{0}_{2\times 4} &
         \mathbf{0}_{2\times 2} & I_{2} & \mathbf{0}_{2\times 4} \\
         \mathbf{0}_{2\times 4} & \mathbf{0}_{2\times 2} & \mathbf{0}_{2\times 2} & \mathbf{0}_{2\times 4} \\
         \mathbf{0}_{4\times 4} & \mathbf{0}_{4\times 2} & \mathbf{0}_{4\times 2} & I_{4}
    \end{array}\right),
$}
\end{equation*}
\(I_{i}\) stands for the \(i \times i\) identity matrix and \(\mathbf{0}_{j\times k}\) is the \(j\times k\) zero matrix. Utilizing the equivalent form of the minimum distance in Lemma \ref{lem:equivalence_definition}, we calculate that \(d_{\min}(\mathcal{C},f,w)=1\), which implies that the upper bound in Corollary \ref{cor:singleton-like bound of vector-linear} is tight.
\end{example}

\subsection{Hamming-Like Bound}
\label{subsec:hamming_bound}

In this subsection, we establish a Hamming-like bound for linear network codes with respect to arbitrary target functions over \(\mathbb{F}_q\), and further specialize it to vector-linear target functions. Finally, we provide an example to compute an upper bound on the minimum distance using the proposed Hamming-like bound.

Let \(f\) be a target function over \(\mathbb{F}_q\), and consider a linear network code \(\mathcal{C}=\{g_{e}:e\in \mathcal{E}\}\) with computing rate \(w\) that is feasible for \((\mathcal{N}, f)\) and has transfer matrix \(K\). For any cut set \(C \in \Lambda(\mathcal{N})\) and any nonnegative integer \(t\), define
\[
G_{C} \triangleq (I-K)^{-1} A_C,
\]
\[
\bar{C} \triangleq \left(\bigcup_{\sigma \in S \setminus I_C} \operatorname{Out}(\sigma)\right) \setminus C,
\]
and the \(t\)-error set on \(C\) as
\begin{equation}\label{eq:Delta_C}
    \Delta_{C}(t) \triangleq \Big\{\mathbf{z}\cdot G_C : \mathbf{z}\in \mathbb{F}_{q}^{|\mathcal{E}|},\; \operatorname{wt}_{H}(\mathbf{z})\leq t,\; \operatorname{supp}(\mathbf{z})\cap \bar{C}=\emptyset\Big\}.
\end{equation}
For a source message \(\mathbf{x}\in \mathbb{F}_{q}^{ws}\), define the decoding set \(S_{C}(\mathbf{x},t) \triangleq g_{C}(\mathbf{x}) + \Delta_{C}(t)\). Since \(S_{C}(\mathbf{x},t)\) depends only on the source messages in \(I_{C}\cup J_C\), we may write it as \(S_{C}((\mathbf{x}_{I_{C}},\mathbf{x}_{J_{C}}),t)\). For notational simplicity, let \(I = I_{C}\) and \(J = J_{C}\).

To establish the Hamming-like bound, we first demonstrate that the decoding sets of appropriate radii generated by distinct equivalence classes are mutually disjoint.

\begin{lemma}\label{lem:hamming_disjoint}
For any fixed \(\mathbf{a}_{J}\in \mathbb{F}_{q}^{w|J|}\), if \(\mathbf{b}_{I}\) and \(\mathbf{b}_{I}'\) are not \((I,J,\mathbf{a}_{J})\)-equivalent, then
\[
    S_{C}((\mathbf{b}_{I}, \mathbf{a}_{J}),t) \cap S_{C}((\mathbf{b}_{I}', \mathbf{a}_{J}),t) = \varnothing,
\]
where \(t=\left\lfloor \frac{d_{\min}(\mathcal{C}, f, w)-1}{2} \right\rfloor\).
\end{lemma}

\begin{proof}
Assume for contradiction that the intersection is nonempty. Then there exist error vectors \(\mathbf{z}_1, \mathbf{z}_2\) satisfying \(\operatorname{wt}_{H}(\mathbf{z}_i)\le t\) and \(\operatorname{supp}(\mathbf{z}_i)\cap \bar{C}=\emptyset\) for \(i=1,2\), such that
\[
    g_{C}(\mathbf{b}_{I},\mathbf{a}_{J})+\mathbf{z}_1\cdot G_C = g_{C}(\mathbf{b}_{I}',\mathbf{a}_{J})+\mathbf{z}_2\cdot G_C.
\]
Let \(\mathbf{z}=\mathbf{z}_1-\mathbf{z}_2\). Then \(\operatorname{wt}_{H}(\mathbf{z})\le 2t \le d_{\min}(\mathcal{C}, f, w)-1\). We have
\begin{equation}\label{eq:message_of_C}
 g_{C}(\mathbf{b}_{I},\mathbf{a}_{J})+\mathbf{z}\cdot G_C = g_{C}(\mathbf{b}_{I}',\mathbf{a}_{J}).
\end{equation}
Since \(\mathbf{b}_{I}\) and \(\mathbf{b}_{I}'\) are not \((I,J,\mathbf{a}_{J})\)-equivalent, there exists \(\mathbf{d}\in \mathbb{F}_{q}^{w|S\setminus(I\cup J)|}\) such that \(f(\mathbf{b}_{I},\mathbf{a}_{J},\mathbf{d})\neq f(\mathbf{b}_{I}',\mathbf{a}_{J},\mathbf{d})\). Combining \eqref{eq:message_of_C} with \(\operatorname{supp}(\mathbf{z}_i)\cap \bar{C}=\emptyset\) for \(i=1,2\), we obtain
\[
    \tilde{g}_{C\cup \bar{C}}((\mathbf{b}_{I},\mathbf{a}_{J},\mathbf{d}),\mathbf{z})=\tilde{g}_{C\cup \bar{C}}((\mathbf{b}_{I}',\mathbf{a}_{J},\mathbf{d}),\mathbf{0}).
\]
Since \(C\cup \bar{C}\) is a global cut, the sink node receives identical information in both cases, i.e.,
\[
    (\mathbf{b}_{I},\mathbf{a}_{J},\mathbf{d})\cdot F+ \mathbf{z}\cdot G=  (\mathbf{b}_{I}',\mathbf{a}_{J},\mathbf{d})\cdot F.
\]
This implies \(d_{\min}(\mathcal{C}, f, w)\le \operatorname{wt}_{H}(\mathbf{z})\), which contradicts \(\operatorname{wt}_{H}(\mathbf{z}) \le d_{\min}(\mathcal{C}, f, w)-1\). Therefore, our assumption must be false, and the intersection of the two decoding sets is empty. This completes the proof.
\end{proof}

By leveraging the disjointness of these decoding sets, we can now establish the Hamming-like bound via a sphere-packing argument.

\begin{theorem}\label{thm:hamming_arbitrary_strong}
Let \(\mathcal{N}\) be a given network and \(f\) a target function over \(\mathbb{F}_{q}\). If there exists a linear network code \(\mathcal{C}\) that is feasible for the model \((\mathcal{N},f)\) and has rate \(w\), then
\[
w\le \min_{C\in \Lambda(\mathcal{N})}
\frac{|C|-\log_{q}|\Delta_C(t)|}
{\log_{q}w_{C,f}},
\]
where \(t=\left\lfloor\frac{d_{\min}(\mathcal{C}, f, w)-1}{2}\right\rfloor\), and \(\Delta_C(t)\) is defined in \eqref{eq:Delta_C}.
\end{theorem}

\begin{proof}
For any source message \(\mathbf{x}\in \mathbb{F}_{q}^{ws}\), it holds that \(|S_{C}(\mathbf{x},t)|=|\Delta_C(t)|\). By Lemma \ref{lem:hamming_disjoint}, the decoding sets generated by distinct \((I,J,\mathbf{a}_J)\)-equivalence classes are disjoint. Hence,
\[
    w_{C,f}^{w}\cdot |\Delta_C(t)| \leq q^{|C|},
\]
where \(t=\left\lfloor\frac{d_{\min}(\mathcal{C}, f, w)-1}{2}\right\rfloor\).
Rearranging yields
\[
    w \le \frac{|C|-\log_{q}|\Delta_C(t)|}{\log_{q}w_{C,f}}.
\]
Since the above inequality holds for any cut set \(C \in \Lambda(\mathcal{N})\), taking the minimum over all cuts completes the proof.
\end{proof}

For vector-linear target functions, substituting the rank-based characterization of \(w_{C,f}\) from Lemma \ref{lem:equiv_classes} into the general bound in Theorem \ref{thm:hamming_arbitrary_strong} yields the following Hamming-like bound.

\begin{corollary}\label{cor:hamming_vector}
Given a network \(\mathcal{N}\) and a vector-linear target function \(f(\mathbf{x})=\mathbf{x}\cdot T\). If there exists a linear network code \(\mathcal{C}\) that is feasible for the model \((\mathcal{N},f)\) and has rate \(w\), then
\[
w\le \min_{C\in \Lambda(\mathcal{N})}
\frac{|C|-\log_{q}|\Delta_C(t)|}
{\operatorname{Rank}(T_{I_{C}})},
\]
where \(t=\left\lfloor\frac{d_{\min}(\mathcal{C}, f, w)-1}{2}\right\rfloor\).
\end{corollary}

To illustrate the derived Hamming-like bound and compare it with the previously established bounds, we apply it to the network described in Example \ref{ex:example_1} and the network code constructed in Example \ref{ex:example_2}.

\begin{example}
We continue to consider the network function computation problem described in Example \ref{ex:example_1} and use the Hamming-like bound to compute an upper bound on the minimum distance of the linear network code \(\mathcal{C}\) constructed in Example \ref{ex:example_2}. 

Choose the cut set \(C=e_{1}\). Then \(|C|=6\) and \(\operatorname{Rank}(T_{I_{C}})=1\). According to Corollary \ref{cor:hamming_vector}, we have
\[
|\Delta_C(t)| \leq q^{|C| - w \operatorname{Rank}(T_{I_C})} = 4,
\]
where \(t=\left\lfloor\frac{d_{\min}(\mathcal{C}, f, w)-1}{2}\right\rfloor\). Since the cut set \(C=e_1\) consists of six parallel edges from \(\sigma_1\), \(G_{C}=\begin{pmatrix} I_{6} \\ \mathbf{0}_{30\times 6} \end{pmatrix}\). Hence, we must have \(t = 0\), i.e., \(\left\lfloor\frac{d_{\min}(\mathcal{C}, f, w)-1}{2}\right\rfloor = 0\), and therefore \(d_{\min}(\mathcal{C}, f, w) \le 2\). 

Thus, applying the Hamming-like bound to \(\mathcal{C}\) yields an upper bound of \(2\) on the minimum distance. This is strictly better than the bound of \(3\) obtained from \cite[Theorem IV.2]{WXG2023}, though it is not as tight as the bound of \(1\) given by the Singleton-like bound in Corollary \ref{cor:singleton-like bound of vector-linear}.
\end{example}

\section{Conclusion}\label{sec:6}

In this paper, we studied the network function computation problem and established cut-set upper bounds on the computing capacity for vector-linear target functions. For networks subject to up to \(\tau\) errors, we derived a necessary condition for the robust computing capacity to be strictly positive, which yielded improved upper bounds applicable to arbitrary target functions. We also established upper bounds on the robust computing capacity for vector-linear target functions, and proved via algebraic methods that these bounds are tight when the coefficient matrix \(T\) is invertible and \(2\tau\) is less than the minimum cut capacity \(C_{\min}\) of the network. Consequently, we fully characterized the robust computing capacity for computing linear or identity functions in networks where a global cut serves as the minimum cut. Furthermore, we demonstrated that strong partitions strictly improve the upper bounds for vector-linear functions, extending a known advantage previously observed only in nonlinear scenarios such as the arithmetic sum function \cite{GYYL2019}.

We defined the minimum distance for function-computing linear network codes to measure the error-tolerant capability against link errors, and proposed both a Singleton-like bound and a Hamming-like bound. For vector-linear target functions, our Singleton-like bound strictly improves upon the existing bound in \cite{WXG2023}. An example was provided to illustrate this improvement and confirm the tightness of our Singleton-like bound. Additionally, we demonstrated that our Hamming-like bound outperforms the result in \cite{WXG2023} in certain scenarios, though it is less tight than our Singleton-like bound.

Many problems in this research direction remain open. For instance, the tightness of the upper bounds on the robust computing capacity is generally unknown. Designing general coding schemes to achieve the Singleton-like bound and developing efficient decoding algorithms are important directions for future research. Addressing these problems is of great importance for pushing network error-correction codes toward practical applications.


\bibliographystyle{IEEEtran}  
\bibliography{references} 

@inproceedings{DPK2016,
  author    = {A. Destounis and G. S. Paschos and I. Koutsopoulos},
  title     = {Streaming big data meets backpressure in distributed network computation},
  booktitle = {Proc. IEEE INFOCOM},
   pages     = {1--9},
  year      = {2016},
 
}

@article{KM2003,
  author    = {R. Koetter and M. M{\'e}dard},
  title     = {An algebraic approach to network coding},
  journal   = {IEEE/ACM Trans. Netw.},
  volume    = {11},
  number    = {5},
  pages     = {782--795},
  year      = {2003}
}

@inproceedings{CY2002,
  author    = {N. Cai and R. W. Yeung},
  title     = {Network coding and error correction},
  booktitle = {Proc. IEEE Inf. Theory Workshop (ITW)},
  year      = {2002},
  pages     = {119--122}
}

@article{JLKH2008,
  author    = {S. Jaggi and M. Langberg and S. Katti and T. Ho and D. Katabi and M. Médard and M. Effros},
  title     = {Resilient network coding in the presence of byzantine adversaries},
  journal   = {IEEE Trans. Inf. Theory},
  volume    = {54},
  number    = {6},
  pages     = {2596--2603},
  year      = {2008}
}

@article{WXG2023,
  author    = {H. Wei and M. Xu and G. Ge},
  title     = {Robust Network Function Computation},
  journal   = {IEEE Trans. Inf. Theory},
  volume    = {69},
  number    = {11},
  pages     = {7070--7081},
  year      = {2023}
}

@misc{wei2024linear,
  author={H. Wei and M. Xu and G. Ge},
  title={Linear Network Coding for Robust Function Computation and Its Applications in Distributed Computing},
  howpublished={\emph{arXiv:2409.10854}},
  note={2024}
}

@article{AFKZ2013,
  author    = {R. Appuswamy and M. Franceschetti and N. Karamchandani and K. Zeger},
  title     = {Linear codes, target function classes, and network computing capacity},
  journal   = {IEEE Trans. Inf. Theory},
  volume    = {59},
  number    = {9},
  pages     = {5741--5753},
  year      = {2013}
}

@article{AF2014,
  author    = {R. Appuswamy and M. Franceschetti},
  title     = {Computing linear functions by linear coding over networks},
  journal   = {IEEE Trans. Inf. Theory},
  volume    = {60},
  number    = {1},
  pages     = {422--431},
  year      = {2014}
}

@article{AFKZ2011,
  author    = {R. Appuswamy and M. Franceschetti and N. Karamchandani and K. Zeger},
  title     = {Network coding for computing: Cut-set bounds},
  journal   = {IEEE Trans. Inf. Theory},
  volume    = {57},
  number    = {2},
  pages     = {1015--1030},
  year      = {2011}
}

@article{HTYG2018,
  author    = {C. Huang and Z. Tan and S. Yang and X. Guang},
  title     = {Comments on cut-set bounds on network function computation},
  journal   = {IEEE Trans. Inf. Theory},
  volume    = {64},
  number    = {9},
  pages     = {6454--6459},
  year      = {2018}
}

@article{GYYL2019,
  author    = {X. Guang and R. W. Yeung and S. Yang and C. Li},
  title     = {Improved upper bound on the network function computing capacity},
  journal   = {IEEE Trans. Inf. Theory},
  volume    = {65},
  number    = {6},
  pages     = {3790--3811},
  year      = {2019}
}

@article{rai2012network,
  title={On network coding for sum-networks},
  author={B. K. Rai and B. K. Dey},
  journal={IEEE Trans. Inf. Theory},
  volume={58},
  number={1},
  pages={50--63},
  year={2012}
}

@article{GBY2024,
  author    = {Xuan Guang and Yang Bai and Raymond W. Yeung},
  title     = {Secure network function computation for linear functions---part {I}: Source security},
  journal   = {IEEE Trans. Inf. Theory},
  volume    = {70},
  number    = {1},
  pages     = {676--697},
  year      = {2024},
}

@article{BGY2026,
  author    = {Yang Bai and Xuan Guang and Raymond W. Yeung},
  title     = {Secure network function computation for linear functions---part {II}: Target-function security},
  journal   = {IEEE Trans. Inf. Theory},
  volume    = {72},
  number    = {8},
  pages     = {6140--6163},
  year      = {2026},
}

@ARTICLE{ZF2026,
  author={Zhou, Qin and Fu, Fang-Wei},
  journal={IEEE Trans. Inf. Theory}, 
  title={Secure Network Function Computation for General Target and Security Functions}, 
  year={2026},
  note={doi: \url{10.1109/TIT.2026.3743011}}
}

@misc{xu2026network,
  title={Network function computation with vector linear target function and security function},
  author={M. Xu and Q. Chen and G. Ge},
  howpublished={\emph{arXiv:2602.07316}},
  note={2026}
}

@INPROCEEDINGS{WBG2026,
  author={Wang, Lizhi and Bai, Yang and Guang, Xuan},
  title={Multi-Dimension Inequality for Secure Network Function Computation}, 
   booktitle={Proc. IEEE Int. Symp. Inf. Theory (ISIT)},
  year={2026},
  pages={1-6},
}

@article{ACLY2000,
  author    = {R. Ahlswede and N. Cai and S.-Y. R. Li and R. W. Yeung},
  title     = {Network information flow},
  journal   = {IEEE Trans. Inf. Theory},
  volume    = {46},
  number    = {4},
  pages     = {1204--1216},
  year      = {2000}
}

@article{LYC2003,
  author    = {S.-Y. R. Li and R. W. Yeung and N. Cai},
  title     = {Linear network coding},
  journal   = {IEEE Trans. Inf. Theory},
  volume    = {49},
  number    = {2},
  pages     = {371--381},
  year      = {2003}
}

@book{Y2008,
  author    = {R. W. Yeung},
  title     = {Information Theory and Network Coding},
  address   = {New York, NY, USA},
  publisher = {Springer},
  year      = {2008}
}

@article{YLC2005,
  author    = {R. W. Yeung and S.-Y. R. Li and N. Cai and Z. Zhang},
  title     = {Network coding theory},
  journal   = {Found. Trends Commun. Inf. Theory},
  volume    = {2},
  number    = {4--5},
  pages     = {241--381},
  year      = {2005}
}

@article{FS2007,
  author    = {C. Fragouli and E. Soljanin},
  title     = {Network coding fundamentals},
  journal   = {Found. Trends Netw.},
  volume    = {2},
  number    = {1},
  pages     = {1--133},
  year      = {2007}
}

@article{FS20072,
  author    = {C. Fragouli and E. Soljanin},
  title     = {Network coding applications},
  journal   = {Found. Trends Netw.},
  volume    = {2},
  number    = {2},
  pages     = {135--269},
  year      = {2007}
}

@article{CY2006,
  author    = {N. Cai and R. W. Yeung},
  title     = {Network error correction, {II}: Lower bounds},
  journal   = {Commun. Inf. Syst.},
  volume    = {6},
  number    = {1},
  pages     = {37--54},
  year      = {2006}
}

@article{YC2006,
  author    = {N. Cai and R. W. Yeung},
  title     = {Network error correction, {I}: Basic concepts and upper bounds},
  journal   = {Commun. Inf. Syst.},
  volume    = {6},
  number    = {1},
  pages     = {19--35},
  year      = {2006}
}

@article{YYN2011,
  author    = {S. Yang and R. W. Yeung and C. K. Ngai},
  title     = {Refined coding bounds and code constructions for coherent network error correction},
  journal   = {IEEE Trans. Inf. Theory},
  volume    = {57},
  number    = {3},
  pages     = {1409--1424},
  year      = {2011}
}

@article{guang2013construction,
  title={Construction of network error correction codes in packet networks},
  author={X. Guang and F.-W. Fu and Z. Zhang},
  journal={IEEE Trans. Inf. Theory},
  volume={59},
  number={2},
  pages={1030--1047},
  year={2013}
}

@article{guang2023revisit,
  title={A revisit of linear network error correction coding},
  author={X. Guang and R. W. Yeung},
  journal={IEEE J. Sel. Areas Inf. Theory},
  volume={4},
  pages={514--523},
  year={2023}
}

@article{matsumoto2011construction,
  title={Construction algorithm for network error-correcting codes attaining the singleton bound},
  author={R. Matsumoto},
  journal={IEICE Trans. Fundam.},
  volume={E90-A},
  number={9},
  pages={1729--1735},
  year={2011}
}

@article{zhang2008linear,
  title={Linear network error correction codes in packet networks},
  author={Z. Zhang},
  journal={IEEE Trans. Inf. Theory},
  volume={54},
  number={1},
  pages={209--218},
  year={2008}
}

@INPROCEEDINGS{ZF2024,
  author={Qin Zhou and Fang-Wei Fu},
  title={Network Function Computation for Vector Linear Functions}, 
  booktitle={Proc. IEEE Inf. Theory Workshop (ITW)}, 
  year={2024},
  pages={735-740}
}

\end{document}